\documentclass[aps, prx, showpacs, a4paper, nofootinbib, superscriptaddress,longbibliography, floatfix]{revtex4-2}
\usepackage{cmap}
\usepackage[utf8]{inputenc}
\usepackage[english]{babel}
\usepackage{amssymb,amsfonts,amsmath,mathtext,longtable,array}
\usepackage{xcolor}
\usepackage[normalem]{ulem}

\usepackage{graphicx}
\graphicspath{{1/}}

\usepackage[unicode,colorlinks]{hyperref}
\usepackage{breakurl}
\usepackage{soul}

\newcommand{\ee}{\text{e}}

\begin{document}
\UseRawInputEncoding

\title{Polarimetry as a tool for probing of gravity}

\author{V.~P.~Stefanov}\email{vladislav.stefanov@unibe.ch}
\affiliation{Institute of Applied Physics, University of Bern, Sidlerstrasse 5,  3012 Bern, Switzerland}

\author{I.~Y.~Rybak}
\affiliation{Cosmology, Gravity, and Astroparticle Physics Group, Center for Theoretical Physics of the Universe, Institute for Basic Science (IBS), Daejeon, 34126, Korea}

\author{A.~Stefanov}
\affiliation{Institute of Applied Physics, University of Bern, Sidlerstrasse 5, 3012 Bern, Switzerland}

\begin{abstract}
We compute the gravitational interaction between two counter-propagating laser pulses and show that it couples their polarizations, so that each pulse acquires a phase that depends on the helicity of the other. When one pulse is circularly polarized, it rotates the polarization of the other, giving rise to a photonic gravitational Faraday (Skrotskii) effect. We suggest experimental schemes in which this coupling allows us to distinguish between quantum and classical gravity. We estimate the signal-to-noise ratios of the corresponding polarization measurements and discuss possible enhancements. The analysis shows that polarimetry can, in principle, discriminate between quantum and classical descriptions of gravity.
\end{abstract}

\date{December 2026}
\maketitle

\section{Introduction}
\label{sec:intro}

A consistent theory of gravity compatible with the quantum field theory framework, which is used to describe all other fundamental interactions, remains an outstanding challenge for both theoretical and experimental research. Gravity is weaker than the other known fundamental interactions by many orders of magnitude at the scale of elementary particles \cite{Arkani-Hamed:2006emk}, so that the regime in which its quantum character would become manifest has never been probed. Decades of theoretical work have produced candidate frameworks but no decisive measurement, and in the absence of experimental data, even the basic question remains open: is the gravitational field a quantum field like the others, or is the metric a classical structure to which quantum matter couples \cite{Oppenheim:2018igd}?

A classical metric sourced by $\langle\hat T_{\mu\nu}\rangle$ cannot be placed in a quantum superposition and therefore cannot entangle two systems that interact only gravitationally, while a quantized metric can. This distinction has motivated proposals for experimental investigations of the nature of gravity, some of which date back many decades \cite{Bronstein1936, Feynman1957}, while others are much more recent \cite{bose2017spin,marletto2017gravitationally,carmona2026evolution, Christodoulou:2018cmk, Carlesso:2019cuh, Krisnanda:2019glc, Marshman:2019sne, Castro-Ruiz:2019nnl, Westphal:2020okx, Carney:2021yfw, Carney:2021vvt, Danielson:2021egj, Bose:2022uxe, Oppenheim:2022xjr, Carney:2018ofe}. Although the technical requirements for performing experiments that test the quantum nature of gravity are very challenging, current technological developments are approaching the level required to carry them out \cite{Bose:2024nhv, bose2026white}.

The main obstacle to these experiments is the decoherence of the quantum properties of massive probes due to their macroscopic scale. On the other hand, light can maintain quantum coherence for a long time~\cite{deleglise2008reconstruction}, but due to its low energy, it is only weakly affected by gravity, and gravitational effects on photonic quantum states have been considered mainly as a source of dephasing~\cite{stefanov2020gravitational}. The goal of this work is to determine whether the quantum properties of light can provide experimental advantages that outweigh the disadvantages arising from its weak gravitational sensitivity.

Indeed, for a single photon pair the induced phase is of order $(\hbar\omega/E_{\rm P})^{2}\approx10^{-56}$ at optical frequencies, and no foreseeable experiment will detect the gravitational interaction of two individual photons \cite{barker1967gravitational}. However, the big number of photons can compensate for this smallness. A kilojoule pulse at the optical frequency contains $N\sim10^{21}$ photons, and the metric perturbation is proportional to the total energy rather than the energy per quantum. The accumulated phase therefore carries a factor $N_1N_2\sim10^{43}$, which converts an inaccessible single-photon coupling into a quantity that can at least be discussed numerically.

Most importantly, light has polarization. This is the point at which the present analysis turns. The polarization of a laser pulse is classically described by the Stokes parameters, and for a coherent state their mean values coincide with the classical ones. Quantum mechanically, however, the Stokes parameters become operators $\hat S_{1,2,3}$ obeying an $SU(2)$ algebra, so that no two of them can be measured simultaneously: their fluctuations set the standard quantum limit of conventional polarimetry~\cite{collett1970stokes,arecchi1972atomic,luis2000quantum,korolkova2002polarization}, and they can be squeezed or entangled even for macroscopic pulses~\cite{iskhakov2012polarization}. Polarization thus provides access to such quantum features as superposition, entanglement and decoherence, all in a system whose gravitational source is macroscopic.

The notion that the polarization of light should couple to gravity is well established. A metric with $h_{0i}\neq0$, where $(i=1,2,3)$ is a spatial index, describes a rotating or current-carrying source, and it must rotate the plane of polarization of light propagating through it. This is the Skrotskii or gravitational Faraday effect \cite{skrotskii1957,Ishihara:1987dv,Kopeikin2002,schneiter2019rotation}, one of a family of polarization-dependent propagation phenomena that includes the gravitational spin-Hall effect \cite{Oancea:2020khc}, asymmetric birefringence \cite{Murk:2024qgj} and non-reciprocity in photon polarization \cite{Noh:2023odx}. A circularly polarized electromagnetic pulse carries angular momentum \cite{allen1992orbital} and therefore sources off-diagonal components of the metric. Two crossing pulses thus rotate the polarization of one another, and the induced phase depends on the product of their helicities.

In the present study, we focus on this interaction between two crossing electromagnetic pulses. Taking two Gaussian pulses of finite transverse and longitudinal extent, we construct the stress tensor to first order in the paraxial parameter $e=1/(k\sigma)$, where $\sigma$ is a beam width and $k$ is a wavenumber. We then solve the linearized Einstein equations for the resulting metric, and obtain the interaction Hamiltonian. Whereas there are metric effects of laser pulses at zero order in $e$ \cite{lageyre2022gravitational,Mehdi2023signatures}, the leading contribution is a polarization-blind Shapiro-type phase \cite{shapiro1964fourth}, and the helicity dependence appears only at order $e_1e_2$, through the spin currents of the individual pulses and their interference term. Working with pulses rather than beams also localizes the interaction in time, so that the effect is a finite modification accumulated during the overlap rather than a permanent feature of the background.

We therefore propose three experimental schemes. In the first, one pulse is circularly and the other linearly polarized, and the plane of polarization of the probe rotates \`a la the Skrotskii effect, but here sourced by light rather than by a rotating mass~\cite{ratzel2016gravitational,schneiter2019rotation}. This is a test of classical general relativity, and we show that for coherent pulses the quantized and semiclassical theories predict the same rotation, so that it cannot distinguish them.

In the second scheme, both pulses are linearly polarized, so their mean helicities vanish. A quantized metric then correlates the two pulses through their helicity fluctuations. In the third scheme the pump is replaced by a squeezed vacuum, which has no definite optical phase. As result, the semiclassical correlation vanishes identically, while the quantum one is enhanced by the large helicity fluctuations of the pump. A nonzero polarimetric correlation therefore falsifies the semiclassical hypothesis, a null test whose conclusion does not depend on the computed value of the coupling.

Finally, we discuss the stochastic extension of semiclassical gravity~\cite{diosi1987universal,nimmrichter2015stochastic,kafri2014classical,bahrami2014schrodinger}, in which the nonlinearity of the mean-field theory is removed at the cost of irreducible decoherence. The direct application of this method to the derived Hamiltonian violates the requirement that the coefficient matrix of the Lindblad generator be positive semidefinite~\cite{Oppenheim:2018igd}, and  the extension has to be constructed with care~\cite{stefanov2025testing} to obtain a completely positive map.

The paper is organized as follows. Section~\ref{sec:model} constructs the quantized four-potential and the stress tensor of a Gaussian pulse, and Section~\ref{sec:metric} computes the metric perturbations. Section~\ref{sec:Hint} derives the interaction Hamiltonian, and Section~\ref{sec:essence} discusses the resulting spin interaction with key examples. The possible experimental configurations are presented in the three subsections of Section~\ref{sec:schemes}, the first giving the Skrotskii rotation (Subsection~\ref{subsec:RH}), the second the stochastic extension (Subsection~\ref{subsec:stoch}) and the third  the quantization tests with coherent and squeezed-vacuum pumps (Subsection~\ref{subsec:HH}). Section~\ref{sec:enhance} examines the available enhancements, and Section~\ref{sec:conclusions} assesses what the resulting sensitivities amount to and concludes the manuscript.

\section{Model}
\label{sec:model}

We consider two short, counter-propagating pulses of large total energy. Each pulse is quantized as a single wavepacket mode for each polarization \cite{titulaer1966density,blow1990continuum}, so that its quantum state is specified by two bosonic operators $\hat a^{(j)}_{R,L}$, and no assumption is made about localized individual photons.

Pulse 1 propagates along $+\hat z$ (with $s_1=+1$) and pulse 2 along $-\hat z$ (with $s_2=-1$). The four-potential of pulse $j$ in radiation gauge ($A^0=0$, $\nabla\!\cdot\!\mathbf A=0$) is
\begin{gather}
    \hat{A}^{(j)\mu}= A^{(j)}_N \sum_{s=R,L}\int d^3\mathbf{k}\,\frac{G^{(j)}(\mathbf k)}{|\mathbf{k}|}\,\ee^{i \mathbf{k}\cdot \mathbf{r}-i |\mathbf{k}|ct}\,\epsilon_s^{(j)\mu}(\mathbf k)\, \hat{a}^{(j)}_s+\text{h.c.},\\
    G^{(j)}(\mathbf k)=\exp\!\left[-\frac{\sigma_j^2}{4}(k_x^2+k_y^2)-\frac{L_j^2}{4}(k_z-s_jk_j)^2\right],
\end{gather}
where $A^{(j)}_N$ is a normalization constant fixed below, $k_j>0$ is the central wavenumber of the pulse $j$, $\hat a^{(j)}_s$ is the annihilation operator of the wavepacket mode with polarization $s$ $[\hat a^{(j)}_s,\hat a^{(j')\dagger}_{s'}]=\delta_{jj'}\delta_{ss'}$ and $\sigma_j$, $L_j$ are the transverse and longitudinal widths. In the paraxial regime $\sigma_j k_j\gg1$, the limit $L_j\to\infty$ recovers a monochromatic beam.

For the circular polarization vectors we use the helicity basis \cite{bliokh2010angular}
\begin{equation}
    \boldsymbol\epsilon^{(j)}_L(\mathbf k)=s_j\,\ee^{is_j\phi}\,
    \frac{\mathbf e_\theta+i\,\mathbf e_\phi}{\sqrt2},
    \qquad
    \epsilon^{(j)\mu}_R=\left(\epsilon^{(j)\mu}_L\right)^{*},
\end{equation}
where $\theta$ and $\phi$ are the polar and azimuthal angles of $\mathbf k$, and $\mathbf e_\theta$, $\mathbf e_\phi$ the corresponding unit vectors. Since $\mathbf e_\theta\times\mathbf e_\phi=\frac{\mathbf k}{|\mathbf k|}$, $\boldsymbol\epsilon^{(j)}_L$ carries helicity $+1$. The phase $s_j \ee^{is_j\phi}$ is a gauge choice \cite{bliokh2010angular}, which we fix separately for each pulse so that the basis is smooth on that pulse's propagation axis, where $\boldsymbol\epsilon^{(1)}_L\to(1,i,0)/\sqrt2$ and $\boldsymbol\epsilon^{(2)}_L\to(1,-i,0)/\sqrt2$. In Cartesian components,
\begin{gather}
    \epsilon^{(1)\mu}_L=\frac{\mathcal N^\mu(\mathbf k)}{\sqrt{2}\,(k_x-i k_y)},
    \qquad
    \epsilon^{(2)\mu}_L=-\frac{\mathcal N^\mu(\mathbf k)}{\sqrt{2}\,(k_x+i k_y)},\\
    \mathcal N^\mu(\mathbf k)=\Big\{0,\ \frac{k_x k_z}{|\mathbf{k}|}-i k_y,\
    \frac{k_y k_z}{|\mathbf{k}|}+i k_x,\
    -\frac{k_x^2+k_y^2}{|\mathbf{k}|}\Big\},
\end{gather}
understood as their limits at $k_x=k_y=0$.

The vectors satisfy $k\!\cdot\!\epsilon_s=0$, $\epsilon_s\!\cdot\!\epsilon_s=0$ and $\epsilon_s\!\cdot\!\epsilon_s^{*}=-1$ exactly (with $k\!\cdot\!k=0$), and $\epsilon_L\!\cdot\!\epsilon_R^{*}=0$ follows. On the respective axes they reduce to $\epsilon^{(1)}_L\to\tfrac{1}{\sqrt2}(0,1,i,0)$ as $\theta\to0$ and $\epsilon^{(2)}_L\to\tfrac{1}{\sqrt2}(0,1,-i,0)$ as $\theta\to\pi$, with no residual azimuthal phase. The two pulses therefore carry fixed helicity and no orbital vortex. 

With time dependence $\ee^{-i|\mathbf k|ct}$, $\epsilon_L$ has positive helicity (spin parallel to $\mathbf k$) for both pulses. We label polarizations in the optical convention \cite{born1999principles}: $L$ ($R$) denotes positive (negative) helicity. This is opposite to the $\pm$ labeling common in the amplitude calculations \cite{bjerrum2018general}.

The polarization state of a quasi-monochromatic beam is described by the Stokes parameters (see the review \cite{goldberg2022quantum}), whose quantum counterparts are \cite{collett1970stokes,arecchi1972atomic,luis2000quantum,korolkova2002polarization}
\begin{align}
    \hat S_0&=\frac{1}{2}\left(\hat a_R^{\dagger}\hat a_R+\hat a_L^{\dagger}\hat a_L\right),
    &\hat S_1&=\frac{1}{2}\left(\hat a_R^{\dagger}\hat a_L+\hat a_L^{\dagger}\hat a_R\right),\\
    \hat S_2&=\frac{i}{2}\left(\hat a_L^{\dagger}\hat a_R-\hat a_R^{\dagger}\hat a_L\right),
    &\hat S_3&=\frac{1}{2}\left(\hat a_R^{\dagger}\hat a_R-\hat a_L^{\dagger}\hat a_L\right),
\end{align}
for each pulse. In terms of linear modes with $\boldsymbol\epsilon^{(j)}_H=\hat x$ and $\boldsymbol\epsilon^{(j)}_V=-s_j\hat y$ on axis, these take the familiar forms
$\hat S_1=\tfrac12(\hat a_H^{\dagger}\hat a_H-\hat a_V^{\dagger}\hat a_V)$,
$\hat S_2=\tfrac12(\hat a_H^{\dagger}\hat a_V+\hat a_V^{\dagger}\hat a_H)$ and
$\hat S_3=\tfrac{1}{2i}(\hat a_H^{\dagger}\hat a_V-\hat a_V^{\dagger}\hat a_H)$.
The linear frames of the two pulses are related by a rotation by $\pi$ about the $x$ axis, which maps pulse 1 onto pulse 2 and leaves helicity invariant, so all Stokes operators have the same meaning for both pulses.

Here $\hat S_0=\hat n/2$ is half the total photon number, and $\hat S_{1,2,3}$ measure the imbalance between horizontal/vertical, diagonal/antidiagonal and right/left circular components. The operators $\hat S_{1,2,3}$ satisfy the $SU(2)$ algebra
\begin{equation}
    \left[\hat S_i,\hat S_j\right]=i\,\epsilon_{ijk}\hat S_k ,    \qquad \left[\hat S_0,\hat S_i\right]=0 .
\end{equation}
A beam of fixed photon number $N$ behaves as a collective spin of length $S=N/2$ on the Poincar\'e sphere, and no two of $\hat S_{1,2,3}$ can be measured simultaneously with arbitrary precision \cite{korolkova2002polarization}. The uncertainty relation $\Delta S_2\,\Delta S_3\ge\tfrac12|\langle\hat S_1\rangle|$ defines the standard quantum limit: a coherent beam polarized along $\hat S_1$ with mean photon number $N$ has isotropic transverse fluctuations $\Delta S_{2,3}=\sqrt{N}/2$, and states below this value are polarization squeezed.

The stress-energy tensor in signature $(+,-,-,-)$ is
\begin{equation}
    T_{\mu\nu}=\frac{1}{\mu_{0}}\left[\frac{1}{4}\eta_{\mu\nu}F_{\alpha\beta}F^{\alpha\beta}-F_{\mu\lambda}F_{\nu}{}^{\lambda}\right],
\end{equation}
whose overall sign is fixed by
$T_{00}=\tfrac12(\varepsilon_{0}E^{2}+B^{2}/\mu_0)>0$. For two pulses the field strength is $\hat F_{\mu\nu}=\hat F^{(1)}_{\mu\nu}+\hat F^{(2)}_{\mu\nu}$, and since $T_{\mu\nu}$ is proportional to $F^2$, it splits as $\hat T_{\mu\nu}=\hat T^{(1)}_{\mu\nu}+\hat T^{(2)}_{\mu\nu}+\hat T^{(12)}_{\mu\nu}$. The operator $\hat T_{\mu\nu}$ is understood to be normal-ordered.

We expand in the paraxial parameter $e_j=1/(k_j\sigma_j)$ \cite{lax1975maxwell,davis1979theory,barton1989fifth}. For pulse 1,
\begin{equation}
   \hat{T}^{(1)}_{\mu\nu}=\mathcal T_1\,
   {\mathcal G^{(1)}}^2
   \left(\hat{\mathfrak{T}}^{(1)}_{0\,\mu\nu}
   +e_1\,\hat{\mathfrak{T}}^{(1)}_{1\,\mu\nu}
   +O(e_1^2)\right),
   \label{eq:T1}
\end{equation}
with
\begin{gather}
   \hat{\mathfrak{T}}^{(1)}_{0\,\mu\nu}=\left[\hat{n}^{(1)}
   -\left(\hat a^{(1)}_R\hat a^{(1)}_L\,\ee^{2ik_1(z-ct)}+\text{h.c.}\right)\right]\mathfrak{M}_{0\,\mu\nu},\\
   \hat{\mathfrak{T}}^{(1)}_{1\,\mu\nu}=\frac{2}{\sigma_{1}}
   \left[2\hat{S}^{(1)}_3\, \mathfrak{M}_1[-y,x]_{\mu\nu}
   +\left(i\,\hat a^{(1)}_R\hat a^{(1)}_L\,\ee^{2ik_1(z-ct)}+\text{h.c.}\right)
   \mathfrak{M}_1[x,y]_{\mu\nu}\right],\\
   \mathcal G^{(j)}=\exp\!\left[-\frac{x^2+y^2}{\sigma_j^2}-\frac{(z-s_j\,ct)^2}{L_j^2}\right],
\end{gather}
with the covariant matrices
\begin{equation}
    \mathfrak{M}_{0\,\mu\nu}=\begin{pmatrix}
1 & 0 & 0 & -1 \\ 0 & 0 & 0 & 0 \\ 0 & 0 & 0 & 0 \\ -1 & 0 & 0 & 1
\end{pmatrix},\qquad
 \mathfrak{M}_1[a,b]_{\mu\nu}=\begin{pmatrix}
0 & a & b & 0 \\ a & 0 & 0 & -a \\ b & 0 & 0 & -b \\ 0 & -a & -b & 0
\end{pmatrix} .
\end{equation}
Here $\hat n=\hat a_R^{\dagger}\hat a_R+\hat a_L^{\dagger}\hat a_L$ is the photon number. The pair operators $\hat a_R\hat a_L$ and $\hat a_R^\dagger\hat a_L^\dagger$ do not conserve photon number and multiply terms oscillating as $2k_j(z-s_jct)$. The tensor of pulse 2 follows from this rotation, $\Lambda=\mathrm{diag}(1,1,-1,-1)$,
\begin{equation}\label{eq:T2}
    \hat T^{(2)}_{\mu\nu}(t,x,y,z)=\Lambda_\mu{}^{\alpha}\Lambda_\nu{}^{\beta}\,
    \hat T^{(1)}_{\alpha\beta}(t,x,-y,-z)\Big|_{1\to2},
\end{equation}
where $|_{1\to2}$ replaces $(k_1,\sigma_1,L_1)$ and the pulse-1 operators by those of pulse 2.

The overall constant is fixed by the energy per photon. To leading order in $e_j$, $\int\hat T^{(j)}_{00}\,d^3x=\hbar\omega_j\,\hat n^{(j)}$, that with $\omega_j=ck_j$ and $\varepsilon_0\mu_0c^2=1$ gives
\begin{equation}
    \mathcal T_j=\frac{2\sqrt2\,\hbar\omega_j}{\pi^{3/2}\sigma_j^2 L_j}=\frac{128\pi^3\left(A^{(j)}_N\right)^2}{\mu_0\,\sigma_j^4L_j^2}.
\end{equation}
and allows to fix the potential normalization $A^{(j)}_N$. The pulse energy enters only through the state, via $E_j=\hbar\omega_j\langle\hat n^{(j)}\rangle$. 

The expansion~\eqref{eq:T1} keeps the leading orders in $e_j$ only. It neglects corrections of relative order $1/(k_jL_j)$ from the longitudinal envelope and of order $z/z_R$ from diffraction (Gouy phase and wavefront curvature), with $z_R=\pi\sigma_j^2/\lambda_j$. The latter are small provided the overlap region, of length $\sim L_j/2$, lies well within the Rayleigh range, $L_j\ll z_R$ .

The leading block $\hat{\mathfrak T}_0$ couples only to $\hat n=2\hat S_0$ and the pair operators, and is insensitive to helicity. The $O(e_j)$ block carries $\hat S_3$, so the helicity content of the stress-energy tensor enters precisely through $\hat S_3$. This term is the azimuthal energy flow of a circularly polarized Gaussian beam. For a fully circular beam, $2|\langle\hat S_3\rangle|=\langle\hat n\rangle$, the ratio of the azimuthal to the longitudinal momentum density at radius $r$ is $2r/(k_j\sigma_j^2)$, in agreement with the spin contribution $\propto\partial_r|u|^2$~\cite{allen1992orbital}. This provides an independent check of the prefactor of $\hat{\mathfrak T}_1$.

Inserting the field strengths at zeroth order in $e_j$ (polarization vectors on the beam axis), we find for the cross term
\begin{equation}
    \hat T^{(12)}_{\mu\nu}=\sqrt{\mathcal T_1\mathcal T_2}\;\mathcal G^{(1)}\mathcal G^{(2)}\Big\{\left[\hat P_1\,\mathfrak M^{-}+\hat P_2\,\mathfrak M^{+}\right]\ee^{i\Phi_{\rm p}}
    -\left[\hat X_1\,\mathfrak M^{-}+\hat X_2\,\mathfrak M^{+}\right] \ee^{i\Phi_{\rm e}}+\text{h.c.}\Big\}_{\mu\nu}+O(e_j),
    \label{eq:T12}
\end{equation}
with
\begin{equation}
\mathfrak M^{\pm}_{\mu\nu}=\begin{pmatrix}0&0&0&0\\0&1&\pm i&0\\0&\pm i&-1&0\\0&0&0&0\end{pmatrix},
\end{equation}
and $\Phi_{\rm p}=(k_1-k_2)z-(k_1+k_2)ct$, $\Phi_{\rm e}=(k_1+k_2)z-(k_1-k_2)ct$. The pair and exchange operators between modes are $\hat P_1=\hat a^{(1)}_R\hat a^{(2)}_L$, $\hat P_2=\hat a^{(1)}_L\hat a^{(2)}_R$, $\hat X_1=\hat a^{(1)}_R\hat a^{(2)\dagger}_R$, $\hat X_2=\hat a^{(1)}_L\hat a^{(2)\dagger}_L$.

As we show below, the zeroth-order term of Eq.~\eqref{eq:T12} sources a metric perturbation that is suppressed by $\sim1/(k_1k_2\sigma_1\sigma_2)\sim e_1e_2$ relative to that produced by a slowly varying source, because it oscillates with $\Phi_{\rm p}$ and $\Phi_{\rm e}$. Its contribution to the interaction Hamiltonian is therefore of the same order as that of the helicity term $\hat{\mathfrak T}^{(j)}_1$, and therefore these two terms suffice at the order of interest.

\section{Metric of pulse}
\label{sec:metric}

To describe the gravitational interaction of the wave packets we must first find the metric they generate. Keeping only the linear perturbation, $g_{\mu\nu}=\eta_{\mu\nu}+h_{\mu\nu}$, and working in de~Donder gauge $\partial^\mu\bar h_{\mu\nu}=0$, the Einstein equations read
\begin{equation}
    \label{Eins_eq}
    -\frac{1}{2}\square h^{(j)}_{\mu\nu}
    =\frac{8\pi G}{c^4} T^{(j)}_{\mu\nu}.
\end{equation}
Here we used that the electromagnetic stress-energy tensor is traceless, so that $\square h=0$; in the absence of incoming gravitational radiation $h=0$, and the trace-reversed perturbation $\bar h_{\mu\nu}$ coincides with $h_{\mu\nu}$.

At this point the nature of $h_{\mu\nu}$ must be specified, because it determines which form of $T_{\mu\nu}$ appears on the right-hand side. If gravity is quantum and the metric may itself be in a superposition, the source is the operator $T_{\mu\nu}=\hat{T}_{\mu\nu}$. If instead gravity is fundamentally classical but couples to quantum matter, the source is the expectation value $T_{\mu\nu}=\langle\hat{T}_{\mu\nu}\rangle$, and the Einstein and Schr\"odinger equations must be solved as a coupled nonlinear system~\cite{moller1962,rosenfeld1963,diosi1984gravitation,bahrami2014schrodinger}.

Within the approximations of Eq.~\eqref{eq:T1}, $T^{(j)}_{\mu\nu}$ depends on $z$ and $t$ only through $u_j=z-s_jct$. The wave operator then reduces to minus the transverse Laplacian, and Eq.~\eqref{Eins_eq} becomes a two-dimensional Poisson problem. For the source~\eqref{eq:T1} it has the exact solution
\begin{equation}\label{eq:h_mn}
    h^{(j)}_{\mu\nu}=-\frac{16\pi G}{c^4}\,\mathcal T_j\,
    \exp\left[-\frac{2u_j^{2}}{L_{j}^{2}}\right]
    \left(\mathfrak{T}^{(j)}_{0\,\mu\nu}\,
    \mathfrak{F}_0(\sigma_j;x,y)
    +e_j\,\mathfrak{T}^{(j)}_{1\,\mu\nu}\,
    \mathfrak{F}_1(\sigma_j;x,y)\right),
\end{equation}
where $\mathfrak{T}$ denotes either $\langle\hat{\mathfrak{T}}\rangle$ or $\hat{\mathfrak{T}}$ according to the hypothesis adopted, $\mathfrak T^{(2)}_{0,1}$ follow from $\mathfrak T^{(1)}_{0,1}$ by the rule~\eqref{eq:T2}, and
\begin{eqnarray}\label{eq:F_0}
    \mathfrak{F}_0(\sigma;x,y)
    &=&-\frac{\sigma^2}{8}\,
    \mathrm{Ein}\!\left[\frac{2(x^2+y^2)}{\sigma^2}\right],
    \qquad
    \mathrm{Ein}(u)\equiv\gamma+\ln u+E_1(u),\\ \label{eq:F_1}
    \mathfrak{F}_1(\sigma;x,y)&=&\frac{\sigma^4}{16\left(x^2+y^2\right)}
    \left(1-\ee^{-2\frac{x^2+y^2}{\sigma^2}}\right),
\end{eqnarray}
where $E_1(u)$ is the exponential integral. They satisfy $\nabla_\perp^2\mathfrak F_0=-\ee^{-2\rho^2/\sigma^2}$ and $\nabla_\perp^2(x\,\mathfrak F_1)=-x\,\ee^{-2\rho^2/\sigma^2}$ (likewise for $y$), with $\rho=\sqrt{x^2+y^2}$. Both are regular on the axis, $\mathrm{Ein}(0)=0$ and $\mathfrak F_1\to\sigma^2/8$, so that the $O(e_j)$ components of $h^{(j)}_{\mu\nu}$, which carry an extra factor $x$ or $y$, vanish linearly in $\rho$.

The logarithmic growth of $\mathfrak{F}_0$ at large $\rho$ is the usual behavior of a two-dimensional Green function; for a real pulse of finite history it is cut off at large $\rho$ by causality and diffraction\footnote{It leaves $h^{(j)}_{\mu\nu}$ defined only up to a term $C\,f(u_j)\,\mathfrak M^{(j)}_{0\,\mu\nu}$, with constant $C$, $f(u_j)=\exp(-2u_j^2/L_j^2)$, $\mathfrak M^{(j)}_{0\,\mu\nu}=l^{(j)}_\mu l^{(j)}_\nu$ and $l^{(j)}_\mu=(1,0,0,-s_j)$. Since $\partial_\mu u_j=-s_j\,l^{(j)}_\mu$, this term has the form of a gauge transformation,
\begin{equation}
    C f(u_j)\,l^{(j)}_\mu l^{(j)}_\nu=\partial_\mu\xi_\nu+\partial_\nu\xi_\mu,
    \qquad
    \xi_\mu=-\tfrac{s_j}{2}\,C\,F(u_j)\,l^{(j)}_\mu,\quad F(u)=\int_{-\infty}^{u}f(u')\,du',
\end{equation}
with $\square\xi_\mu=0$, so it preserves the de~Donder gauge. Its generator, however, does not vanish at infinity: $F(u_j)$ tends to the constant $\int f\,du$ on one side of the pulse, which is where the other pulse comes from. By $\partial_\mu T^{\mu\nu}=0$ its contribution to $\int d^4x\,h^{(j)}_{\mu\nu}T^{\mu\nu}$ reduces to a boundary term that does not vanish, and it shifts the phase by a constant multiple of $\hat n^{(1)}\hat n^{(2)}$, i.e.\ it changes $\phi_0$ (Sec.~\ref{sec:Hint} and App.~\ref{app:phases}). Since $\hat S_0$ commutes with all Stokes operators, no polarization observable is affected.}. We fix the constant by the condition $\mathfrak F_0(\rho=0)=0$.

The cross term of the stress-energy tensor~\eqref{eq:T12} depends on both $z$ and $t$, rather than on a single combination of them, and its metric perturbation cannot be written in a closed form similar to Eq.~\eqref{eq:h_mn}. However, each of its terms oscillates rapidly in both $z$ and $t$: on $\ee^{i\Phi_{\rm p}}$ ($\ee^{i\Phi_{\rm e}}$) the operator $\square$ acts as $-4k_1k_2$ ($+4k_1k_2$), up to relative corrections of order $1/(k_1k_2\sigma_1\sigma_2)$ and $1/(k_jL_j)$. This is sufficient for the order $O(e_j^2)$ kept in the interaction Hamiltonian, and gives
\begin{equation}\label{eq:h12}
    h^{(12)}_{\mu\nu}=\frac{16\pi G}{c^4}\frac{\sqrt{\mathcal T_1\mathcal T_2}}{4k_1k_2}\;\mathcal G^{(1)}\mathcal G^{(2)}\Big\{\left[ P_1\mathfrak M^-+ P_2\mathfrak M^+\right]\ee^{i\Phi_{\rm p}}
    +\left[ X_1\mathfrak M^-+ X_2\mathfrak M^+\right]\ee^{i\Phi_{\rm e}}+\text{h.c.}\Big\}_{\mu\nu},
\end{equation}
where $P_j$ (and $X_j$) denotes either $\langle\hat{P_j}\rangle$ or $\hat{P}_j$ (and $\langle\hat{X_j}\rangle$ or $\hat{X_j}$), similarly to Eq.~\eqref{eq:h_mn}. The sign of the exchange term is reversed relative to Eq.~\eqref{eq:T12} because $\square$ has opposite signs on the two phases. Relative to $h^{(j)}_{\mu\nu}$, Eq.~\eqref{eq:h12} is suppressed by $\sim1/(4k_1k_2\sigma_1\sigma_2)\sim e_1e_2/4$.

\section{The gravitational interaction Hamiltonian}
\label{sec:Hint}

In the weak-field regime, one can write $g_{\mu\nu}=\eta_{\mu\nu}+h_{\mu\nu}$ with $|h_{\mu\nu}|\ll1$. Expanding the curved-space Maxwell action,
\begin{equation}
    S_{\rm EM}=-\frac{1}{4\mu_{0}}\int d^{4}x\,\sqrt{-g}\,g^{\mu\alpha}g^{\nu\beta}F_{\mu\nu}F_{\alpha\beta},
\end{equation}
to first order in $h_{\mu\nu}$ separates the Lagrangian density into the flat-space part $\mathcal{L}_{(0)}=-F_{\mu\nu}F^{\mu\nu}/4\mu_{0}$ and the linear gravity-matter coupling
\begin{equation}
    \mathcal{L}_{(1)}=\frac{1}{2\mu_{0}}\,h^{\mu\nu}F_{\mu\lambda}F_{\nu}{}^{\lambda}=-\frac{1}{2}\,h^{\mu\nu}T_{\mu\nu}.
    \label{eq:L1}
\end{equation}

Because $\mathcal{L}_{(1)}$ depends on the field velocities through $F_{0i}$, the conjugate momentum receives a first-order correction that must be accounted for when constructing the Hamiltonian,
\begin{equation}
    \Pi^{\alpha}=\Pi^{\alpha}_{(0)}+\Pi^{\alpha}_{(1)},\qquad \Pi^{\alpha}_{(1)}
    =\frac{\partial\mathcal{L}_{(1)}}{\partial(\partial_{0}A_{\alpha})}\bigg|_{h},
\end{equation}
the derivative being taken at fixed $h_{\mu\nu}$, since $\mathcal{L}_{(1)}$ contains no time derivatives of $h_{\mu\nu}$. Performing the Legendre transformation $\mathcal{H}=\Pi^{\alpha}\partial_{0}A_{\alpha}-\mathcal{L}$ \emph{at fixed momentum} and expanding, the velocity correction $\partial_{0}A_{\alpha}=\partial_{0}A^{(0)}_{\alpha}+\delta(\partial_{0}A_{\alpha})$ cancels against the corresponding variation of $\mathcal{L}_{(0)}$, by virtue of
$\Pi^{\alpha}_{(0)}=\partial\mathcal{L}_{(0)}/\partial(\partial_{0}A_{\alpha})$. For a prescribed metric perturbation one is left with
\begin{equation}    
    H_{\rm int}(t)=-\int d^{3}x\;\mathcal{L}_{(1)}=\frac{1}{2}\int d^{3}x\;h^{\mu\nu}(t,\mathbf{x})\,T_{\mu\nu}(t,\mathbf{x}) \label{eq:Hint}
\end{equation}
to first order in $h_{\mu\nu}$, with $T_{\mu\nu}$ evaluated on the unperturbed canonical fields~\cite{lagouvardos2021gravitational}. The Legendre contribution is therefore present but cancels\footnote{Reference~\cite{Mehdi2023signatures} retains an additional contribution in the interaction Hamiltonian. We do not reproduce this term: it arises if the expansion is performed at fixed velocity $\partial_{0}A_{\alpha}$ rather than at fixed conjugate momentum. The two prescriptions give the same energy but different functions on phase space, and only the latter is canonically conjugate to $A_{i}$ once $h_{\mu\nu}\neq0$.}. Eq.~\eqref{eq:Hint} holds only at $O(h)$: at second order the shift in the velocity-momentum relation contributes and the simple identification fails. Also, $h_{\mu\nu}$ is treated throughout as an external field sourced by the companion pulse; were it dynamical, its own momenta and the gravitational constraints would have to be included in the transformation.

The interaction Hamiltonian \eqref{eq:Hint} splits into three blocks,
\begin{align}
    H_{\rm int}(t)=\int d^{3}x\;\Big(&\mathcal{H}^{(1)\rightarrow(1)}+\mathcal{H}^{(2)\rightarrow(2)}+\mathcal{H}^{(12)\rightarrow(12)}\label{H_1}\\
    &+\mathcal{H}^{(1)\rightarrow(12)}+\mathcal{H}^{(2)\rightarrow(12)}+\mathcal{H}^{(12)\rightarrow(1)}+\mathcal{H}^{(12)\rightarrow(2)}\label{H_2}\\
    &+\mathcal{H}^{(1)\rightarrow(2)}+\mathcal{H}^{(2)\rightarrow(1)}\Big),\label{H_3}
\end{align}
where $\mathcal H^{(a)\rightarrow(b)}=1/2\,h^{(a)}_{\mu\nu}T^{(b)\mu\nu}$ and $h^{(a)}$ is the metric perturbation sourced by $T^{(a)}$. 

The first block \eqref{H_1} contains the self-action terms. At zeroth order in $e_j$ the self-action of each pulse vanishes, $\mathcal H^{(j)\rightarrow(j)}=0$, since a single pulse is a null dust and $\mathfrak M_0{}_{\mu\nu}\mathfrak M_0{}^{\mu\nu}=0$, since collinear photons do not attract \cite{faraoni1999gravitational,ratzel2016gravitational}. Only the self-action of the cross term $\mathcal H^{(12)\rightarrow(12)}$ contributes. Its tensor structure is complex null, $\mathfrak M^{\pm}{}_{\mu\nu}\mathfrak M^{\pm\,\mu\nu}=0$, but each term meets its Hermitian conjugate, for which the oscillating phases cancel and $\mathfrak M^{+}{}_{\mu\nu}\mathfrak M^{-\,\mu\nu}=4$.

The second block \eqref{H_2} vanishes at zeroth order in $e_j$, since $h^{(j)}\propto\mathfrak M_0$ has only $0$ and $z$ components while $T^{(12)}\propto\mathfrak M^{\pm}$ is purely transverse. Beyond this order the terms remain suppressed: unlike $\mathcal H^{(12)\rightarrow(12)}$, they contain the oscillating phase $e^{i\Phi_{\rm e,p}}$ only once, without a conjugate partner to cancel it, and integration over the collision gives a factor $\exp[-O(k_j^2L_j^2)]$.

The third block \eqref{H_3} gives the main effect: the action of the metric perturbation of each pulse on the other.

To analyze the result of the interaction we need the evolution operator, the solution of the Schr\"odinger equation in the interaction picture. After the cycle averaging, $H_{\rm int}(t)$ at different times differs only by a scalar factor, so no time ordering is required, and the state after the collision ($t\to+\infty$) follows from $\hat U=\exp\left[i\hat\Phi\right]$, with the phase operator obtained from
\begin{equation}
    -\frac{1}{\hbar}\int\limits_{-\infty}^{\infty} dt\,H_{\rm int}(t)
    =-\frac{1}{\hbar}\int dt\int d^{3}x\;\left(\mathcal{H}^{(1)\rightarrow(2)}+\mathcal{H}^{(2)\rightarrow(1)}+\mathcal{H}^{(12)\rightarrow(12)}\right).
\end{equation}
Using the stress-energy tensors \eqref{eq:T1}, \eqref{eq:T2} and \eqref{eq:T12} together with the metrics \eqref{eq:h_mn} and \eqref{eq:h12} (details in App.~\ref{app:phases}), the individual terms are, for the quantum model of gravity,
\begin{eqnarray}
    -\frac{1}{\hbar}\int dt\int d^{3}x\;\mathcal{H}^{(1)\rightarrow(2)}&=&-\frac{1}{\hbar}\int dt\int d^{3}x\;\mathcal{H}^{(2)\rightarrow(1)}
    =\phi_0\,\hat{S}^{(1)}_0\hat{S}^{(2)}_0+\phi_1\,\hat{S}^{(1)}_3\hat{S}^{(2)}_3,\nonumber\\
    -\frac{1}{\hbar}\int dt\int d^{3}x\;\mathcal{H}^{(12)\rightarrow(12)}&=&2\,\phi_1\hat{S}^{(1)}_3\hat{S}^{(2)}_3.
\end{eqnarray}
Here $\mathcal H^{(1)\rightarrow(2)}$ and $\mathcal H^{(2)\rightarrow(1)}$ are the same two-mode operator, and each term of $H_{\rm int}$ couples a source to a field generated by the pulses themselves. The factor in front of the cross term follows from the energy of a linear field coupled to its own source. Eliminating $h_{\mu\nu}$ by its field equation, the field Lagrangian contributes $+\tfrac14 hT$ on shell, so that the effective interaction is half of the probe-in-an-external-field coupling. The two-mode phase is
\begin{equation}
    \hat\Phi_{qu}=-\frac{1}{2\hbar}\int\limits_{-\infty}^{\infty} dt\,H_{\rm int}(t)
    =\phi_0\,\hat{S}^{(1)}_0\hat{S}^{(2)}_0+2\phi_1\,\hat{S}^{(1)}_3\hat{S}^{(2)}_3.
    \label{eq:Phi_q}
\end{equation}

For the classical model, each term acts on one mode in the mean field of the other:
\begin{eqnarray}
    -\frac{1}{\hbar}\int dt\int d^{3}x\;\mathcal{H}^{(1)\rightarrow(2)}_{\rm cl}&=&\phi_0\,\langle\hat{S}^{(1)}_0\rangle\hat{S}^{(2)}_0+\phi_1\,\langle\hat{S}^{(1)}_3\rangle\hat{S}^{(2)}_3,\nonumber\\
    -\frac{1}{\hbar}\int dt\int d^{3}x\;\mathcal{H}^{(2)\rightarrow(1)}_{\rm cl}&=&\phi_0\,\hat{S}^{(1)}_0\langle\hat{S}^{(2)}_0\rangle+\phi_1\,\hat{S}^{(1)}_3\langle\hat{S}^{(2)}_3\rangle,\nonumber\\
    -\frac{1}{\hbar}\int dt\int d^{3}x\;\mathcal{H}^{(12)\rightarrow(12)}_{\rm cl}&=&\frac{\phi_1}{4}\sum_{i=1,2}\left[\left(\langle\hat X_i\rangle\hat X_i^\dagger+\langle\hat X_i^\dagger\rangle\hat X_i\right)
    -\left(\langle\hat P_i\rangle\hat P_i^\dagger+\langle\hat P_i^\dagger\rangle\hat P_i\right)
    \right]=\phi_1 \hat{\mathcal K}.
\end{eqnarray}

These are distinct single-mode generators, and the phase operator is their sum,
\begin{equation}
    \hat\Phi_{\rm cl}=-\frac{1}{\hbar}\int\limits_{-\infty}^{\infty} dt\,H^{\rm cl}_{\rm int}(t)
    =\phi_0\left(\langle\hat{S}^{(1)}_0\rangle\hat{S}^{(2)}_0+\hat{S}^{(1)}_0\langle\hat{S}^{(2)}_0\rangle\right)
    +\phi_1\left(\langle\hat{S}^{(1)}_3\rangle\hat{S}^{(2)}_3+\hat{S}^{(1)}_3\langle\hat{S}^{(2)}_3\rangle\right)+
    \phi_1 \hat{\mathcal K}.
    \label{eq:Phi_cl}
\end{equation}
For states without a definite optical phase (with $\langle\hat a^{(j)}_{R,L}\rangle=0$ like in Fock states), it vanishes $\hat{\mathcal K}=0$. The coefficients are \footnote{The coefficient $\phi_0$ depends on the convention $\mathfrak F_0(\rho=0)=0$ for the additive constant of the logarithmic potential; neither its value nor its sign is a physical prediction. Since $\hat S_0$ commutes with all Stokes operators, this does not affect any polarization observable (see App.~\ref{app:phases}).}
\begin{equation}\label{eq:phi}
    \phi_0=-\frac{16 E_1E_2}{E_P^2}\ln\!\left(\frac{\sigma_1^2+\sigma_2^2}{\sigma_1 \sigma_2}\right),\qquad
    \phi_1=\frac{32E_1E_2}{E_P^2}\,\frac{1}{k_1k_2(\sigma_1^2+\sigma_2^2)} .
\end{equation}

It is worth mentioning that the observable computed here is not a force. The pulses exchange no momentum; what accumulates is a nonlinear phase of the cross-Kerr form $\phi_0\hat n_1\hat n_2$ \cite{Mehdi2023signatures}, with gravity supplying the nonlinearity. The helicity selection rule of Ref.~\cite{bjerrum2018general}, following the original gravitational light-by-light calculation of Ref.~\cite{barker1967gravitational}, concerns the scattering amplitude and hence the deflection. The helicity-dependent part of our result, $\phi_1\propto e_1e_2$, vanishes in the plane-wave limit in which that amplitude is evaluated, while $\phi_0$ is helicity-blind and consistent with the known attraction between antiparallel beams.

\section{Spin interaction}
\label{sec:essence}

The quantum generator, Eq.~\eqref{eq:Phi_q}, has the typical entangling form: it is a product of photon-number operators of the two pulses, so the phase acquired by one pulse depends on the photon number of the other. In addition, the $\phi_1$ term changes sign with the relative helicity of the photons. However, the classical generator Eq.~\eqref{eq:Phi_cl} shows a less expected feature. Its direct terms act on each pulse separately, through the expectation values of the other pulse, and do not mix the modes. Nevertheless, the cross term $\phi_1\hat{\mathcal K}$ originates from the interference part $\hat T^{(12)}_{\mu\nu}$ of the stress-energy tensor and acts on both pulses jointly. Its oscillating factors $\ee^{\pm i\Phi_{p,e}}$ cancel in the phase-matched product $h^{(12)}T^{(12)}$, so it survives the spatial and temporal integration and provides an entanglement. Entanglement generation by classical gravity has recently been claimed~\cite{aziz2025classical} and disputed~\cite{marletto2025local,diosi2025noclassical,marletto2025cannot,gundhi2026can}. In the present case its origin is clear: the pulses overlap, and $\hat{\mathcal K}$ is a joint operator of both pulses rather than an interaction transmitted between separated subsystems. It therefore does not contradict the no-go theorem~\cite{galley2022nogo}, which assumes that the two systems interact only through the gravitational mediator.

These expressions have a transparent reading for single-photon Fock state. We can write for an initially factorizable state $|\Psi(0)\rangle=|\Psi_1(0)\rangle\otimes|\Psi_2(0)\rangle$, where the pulse states with certain the helicity is $|1_R,0_L\rangle$ or $|0_R,1_L\rangle$, up to a common phase,
\begin{eqnarray}
    |1_R,0_L\rangle^{(1)} \otimes |1_R,0_L\rangle^{(2)}&\rightarrow& \ee^{i\phi_1/2}\,|1_R,0_L\rangle^{(1)} \otimes |1_R,0_L\rangle^{(2)},\label{RR}\\
    |0_R,1_L\rangle^{(1)} \otimes |1_R,0_L\rangle^{(2)}&\rightarrow& \ee^{-i\phi_1/2}\,|0_R,1_L\rangle^{(1)} \otimes |1_R,0_L\rangle^{(2)},\label{RL}
\end{eqnarray}
the same for classical and quantum gravity, and here the sign is set by the product of the two helicities. Both states are eigenstates of $\hat S_3^{(1)}\hat S_3^{(2)}$ and the evolution is a pure phase. The helicity-dependent phases $\pm\phi_1/2$ coincide in the quantum and classical cases, whereas the polarization-independent phase is $\phi_0/4$ and $\phi_0/2$, respectively.\footnote{The term $\phi_0$ is polarization independent and, for states with a fixed photon number in each pulse, contributes only a common phase; we omit it here and below.}

The situation changes if one pulse is prepared in a superposition of circular states, for instance with a linear polarization in pulse~1,
\begin{equation}
     |1_H,0_V\rangle^{(1)}=\frac{1}{\sqrt{2}}\left( |1_R,0_L\rangle^{(1)}+ |0_R,1_L\rangle^{(1)}\right).
\end{equation}
Quantum gravity acts linearly, so each component acquires the phase of Eqs.~\eqref{RR}--\eqref{RL},
\begin{equation}\label{HRq}
     |1_H,0_V\rangle^{(1)} \otimes |1_R,0_L\rangle^{(2)}\rightarrow \frac{1}{\sqrt{2}}\left(\ee^{i \phi_1/2}|1_R,0_L\rangle^{(1)}+\ee^{-i \phi_1/2}|0_R,1_L\rangle^{(1)}\right) \otimes |1_R,0_L\rangle^{(2)}.
\end{equation}

Classical gravity, in contrast, gives
\begin{equation}\label{HR}
     |1_H,0_V\rangle^{(1)} \otimes |1_R,0_L\rangle^{(2)}\rightarrow \frac{1}{\sqrt{2}}\left(\ee^{i \phi_1/4}|1_R,0_L\rangle^{(1)}+\ee^{-i \phi_1/4}|0_R,1_L\rangle^{(1)}\right) \otimes |1_R,0_L\rangle^{(2)},
\end{equation}
since $\langle\hat S_3^{(1)}\rangle=0$ and $\hat{\mathcal K}=0$ for Fock states, so that pulse~2 acquires no helicity-dependent phase at all, and the back-action term $\phi_1\langle\hat S_3^{(1)}\rangle\hat S_3^{(2)}$ that contributes half of the phase in Eqs.~\eqref{RR}-\eqref{RL} is absent. 

Crucially, \eqref{HR} is \emph{not} the superposition of \eqref{RR} and \eqref{RL}: in the semiclassical equations the generator depends on the state itself, so the map is nonlinear and the image of a superposition differs from the superposition of the images. This is the well-known pathology of Schr\"odinger-Newton dynamics \cite{bahrami2014schrodinger}, which breaks linearity and with it the usual arguments for causality and the absence of superluminal signaling \cite{gisin1989stochastic,polchinski1991weinberg}.

Quantum gravity behaves differently. The dynamics \eqref{eq:Phi_q} is unitary by construction and free of the above difficulties. Taking both modes linearly polarized one finds, up to a common phase,
\begin{equation}\label{HH}
    |1_H,0_V\rangle^{(1)} \otimes|1_H,0_V\rangle^{(2)}\rightarrow \cos\left[\frac{\phi_1}{2}\right]|1_H,0_V\rangle^{(1)} \otimes|1_H,0_V\rangle^{(2)}-i \sin\left[\frac{\phi_1}{2}\right]|0_H,1_V\rangle^{(1)} \otimes|0_H,1_V\rangle^{(2)},
\end{equation}
whereas the classical prescription yields only an overall phase: $\langle\hat S_3^{(j)}\rangle=0$ in both modes, so that $\phi_1$ is absent entirely. Two photons prepared with definite, identical linear polarization thus acquire a finite amplitude to be found jointly flipped to the orthogonal polarization, and the final state in Eq.~\eqref{HH} is manifestly non-factorizable. The generation of entanglement between the two modes is a signature of the quantum character of the gravitational field, as argued in~\cite{bose2017spin,marletto2017gravitationally,galley2022nogo}.

\section{Polarimetry}
\label{sec:schemes}

Nevertheless, experimental verification of the described single-photon interaction is out of reach, because the effect is extremely small. Indeed, for a photon in the optical range, $\lambda=800\,$nm, with a waist near the diffraction limit $k_j\sigma_j\approx\pi$, one finds $\phi_1=16\,l_P^2/\sigma^2\approx2.6\times10^{-56}$.

However, the helicity coupling is expressed through the Stokes operator $\hat{S}_3$, which allows us to treat the interaction in polarimetric terms, using the SU(2)-coherent states introduced above. For fully polarized coherent states, instead of \eqref{RR} and \eqref{RL} the mean amplitudes evolve as
\begin{eqnarray}
\left\vert\alpha_R,0_L\right\rangle^{(1)} \otimes \vert\beta_R,0_L\rangle^{(2)}:&\quad&
\langle\hat a_R^{(1)}\rangle\simeq\alpha\, \ee^{i \phi_1|\beta|^2/2},\qquad
\langle\hat a_R^{(2)}\rangle\simeq\beta\, \ee^{i \phi_1|\alpha|^2/2},\\
|0_R,\alpha_L\rangle^{(1)} \otimes \left|\beta_R,0_L\right\rangle^{(2)}:&\quad&
\langle\hat a_L^{(1)}\rangle\simeq\alpha\, \ee^{-i \phi_1|\beta|^2/2},\qquad
\langle\hat a_R^{(2)}\rangle\simeq\beta\, \ee^{-i \phi_1|\alpha|^2/2},
\end{eqnarray}
where $|\alpha|^2=N_1$ and $|\beta|^2=N_2$ are the photon numbers of the pulses, $N_j\approx4\times10^{21}$ for a 1~kJ pulse at 800~nm. These mean amplitudes are the same for quantum and classical gravity for coherent states. Each photon now acquires the phase $\phi_1N_2/2\approx5\times10^{-35}$, enhanced by the photon number of the other pulse.

For a circularly polarized pump the direct term alone rotates the polarization plane of the probe by $\phi_1N_2/4=8GE_2/[c^4k_2(\sigma_1^2+\sigma_2^2)]$, which coincides with the classical result for a test ray counter-propagating to a circularly polarized laser beam~\cite{schneiter2019rotation}, averaged over the probe profile. The cross term $h^{(12)}T^{(12)}$, sourced by the interference of the two pulses, lies beyond the test-field approximation and doubles this rotation.

\begin{figure}[t]
    \centering 
        \begin{minipage}{0.48\textwidth}
         (a)\\
        \centering
         \includegraphics[width=0.8\columnwidth]{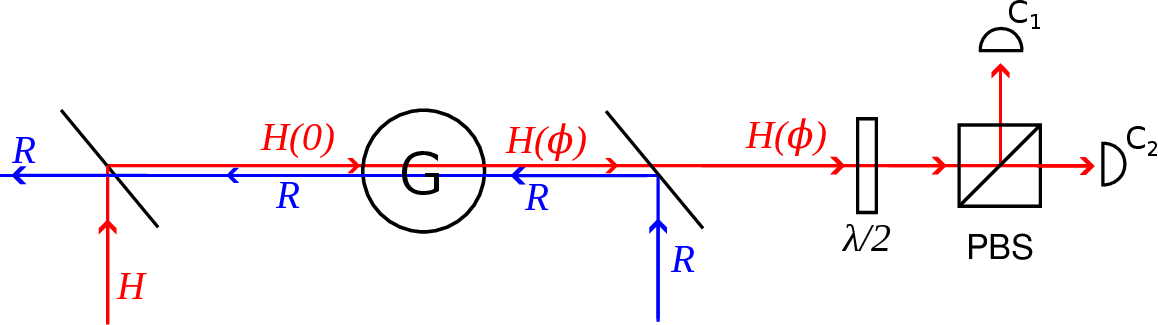}\\    
        \end{minipage}
        \begin{minipage}{0.48\textwidth}
          (b)   \\
        \centering
        \includegraphics[width=1\columnwidth]{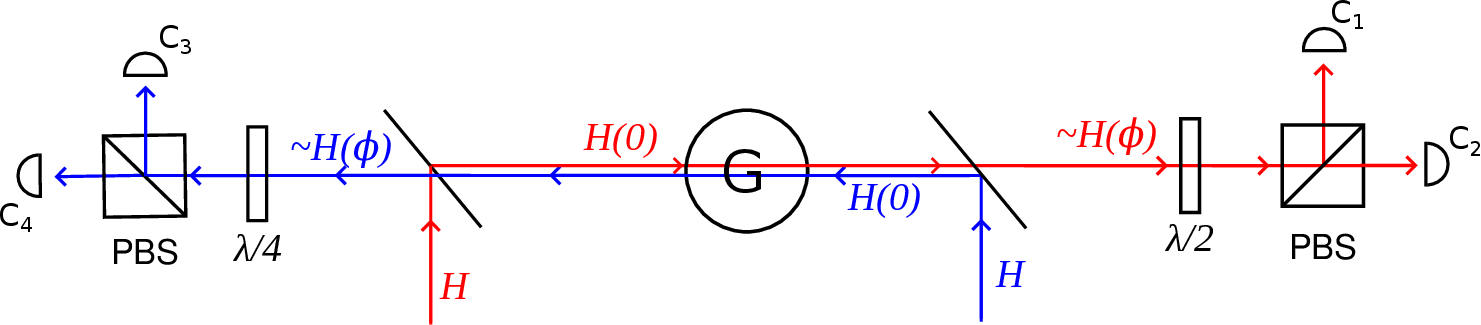}\\
        \end{minipage}
    \hfill
    \caption{Proposed schemes: two counter-propagating pulses analyzed by polarimeters after the collision. (a) RH: a circular source rotates the polarization of a linear probe (photonic Skrotskii effect); for coherent pulses the rotation is the same in quantum and semiclassical gravity. (b) HH: both pulses linear; the correlation $\langle\hat S^{(1)}_2\hat S^{(2)}_3\rangle$ is four times larger for a quantized metric than in semiclassical gravity. With the source replaced by a squeezed vacuum (HB), the same arrangement gives a null test: the correlation vanishes in semiclassical gravity and is nonzero only for a quantized metric.}
    \label{fig:schemes}
\end{figure}

With this huge enhancement of the phase it makes sense to calculate the signal-to-noise ratio (SNR) for the schemes illustrated in Fig.~\ref{fig:schemes}.

It is worth mentioning that the gravitational coupling is not the only interaction between the pulses. Two counter-propagating beams also interact through the Euler-Heisenberg effective Lagrangian of QED~\cite{heisenberg1936folgerungen}, which is maximal in this geometry, vanishes for co-propagating beams, and is itself polarization dependent~\cite{mehdi2026quantum}. At optical frequencies it exceeds the gravitational coupling by many orders of magnitude and constitutes the dominant background for all schemes below. Being a quantum interaction, it correlates the polarizations of the pulses irrespective of whether gravity is quantized. The two couplings scale differently, however: at fixed geometry $\phi_1\propto E_1E_2/(k_1k_2)$ does not depend on frequency, whereas the QED coupling grows as $\omega_1\omega_2$, so that they can be separated in principle by varying the frequency. In what follows we consider the gravitational contribution alone.

\subsection{Test of the gravitational Skrotskii effect}
\label{subsec:RH}

In Fig.~\ref{fig:schemes}(a) the probe pulse is prepared in H polarization by a polarizer and a half-wave plate, passes a dichroic mirror, meets a counter-propagating pump pulse, interacts with it gravitationally, and then passes through the second dichroic mirror. A set of wave plates maps the polarization basis onto the axes of the subsequent polarizing beamsplitter, which allows one to measure a chosen $\langle \hat S_j\rangle$. For $\hat S_2$, a half-wave plate at $22.5^{\circ}$ rotates linear polarization by $45^{\circ}$ and thereby maps the diagonal/antidiagonal basis onto the beamsplitter axes. The signals of the output channels $C_{1,2}$ are proportional to the photon numbers, and give $\langle C_1-C_2\rangle=2\langle \hat{S}_2\rangle$.

The state after the interaction in the classical gravitational model is, to leading order in $\phi_1$,
\begin{equation}\label{phi_clas_RH}
   | \Psi\rangle\simeq\Big|\left(\frac{\alpha}{\sqrt{2}}\ee^{i\phi_1 |\beta|^2/2}\right)_R,\left(\frac{\alpha}{\sqrt{2}}\ee^{-i\phi_1 |\beta|^2/2}\right)_L\Big\rangle\otimes|\beta_R,0_L\rangle.
\end{equation}
The pump acquires no helicity-dependent phase, since $\langle\hat S_3^{(1)}\rangle=0$. Beyond leading order, $\hat{\mathcal K}$ adds a weak two-mode squeezing of the modes $L^{(1)}$ and $R^{(2)}$, which is discussed below.

If we define the SNR as
\begin{eqnarray}
    \mathrm{SNR}=\frac{\big|\,\langle\hat S_i\rangle_{\rm out}-\langle\hat S_i\rangle_{\rm in}\,\big|}{\sqrt{\mathrm{Var}(\hat S_i)}},
\end{eqnarray}
then  we have $\langle\hat S_2\rangle_{\rm in}=0$, $|\langle\hat S_2\rangle_{\rm out}|=\frac{|\alpha|^2}{2} \sin\left(\phi_1|\beta|^2\right)$, and $\mathrm{Var}(\hat S_2)=|\alpha|^2/4$.

The resulting SNR is
\begin{eqnarray}
    \mathrm{SNR}_{RH}=|\alpha|\sin\left(\phi_1|\beta|^2\right)\approx\phi_1 |\beta|^2|\alpha|=\phi_1 \sqrt{N_1}\,N_2.
\end{eqnarray}

If the metric is treated as a quantum field, the generator $2\phi_1\hat S_3^{(1)}\hat S_3^{(2)}$ of Eq.~\eqref{eq:Phi_q} retains both helicity operators, and the pump can no longer be replaced by its mean. The mechanism is most easily seen by resolving the pump in the photon-number basis, in which the interaction is diagonal:
\begin{equation}
    |\Psi\rangle=\sum_N \ee^{-|\beta|^{2}/2}\frac{\beta^{N}}{\sqrt{N!}}\,\Big|\left(\tfrac{\alpha}{\sqrt2}\ee^{i\phi_1N/2}\right)_R,
    \left(\tfrac{\alpha}{\sqrt2}\ee^{-i\phi_1N/2}\right)_L\Big\rangle^{(1)}
    \otimes\big|N_R,0_L\big\rangle^{(2)}.
    \label{eq:entangled}
\end{equation}

Each pump photon-number branch now carries its own probe polarization, rotated by its own angle, and the state does not factorize. This is the main difference between the two models (compare with Eq.~\eqref{phi_clas_RH}).

After tracing over the pump state (the number states being orthogonal, $\langle N_R,0_L|N'_R,0_L\rangle=\delta_{NN'}$), no cross terms survive and the probe becomes a mixture of rotated coherent states,
\begin{equation}
    \rho^{(1)}=\sum_N e^{-|\beta|^{2}}\frac{|\beta|^{2N}}{N!}\,    \Big|\left(\tfrac{\alpha}{\sqrt2}e^{i\phi_1 N/2}\right)_R,
    \left(\tfrac{\alpha}{\sqrt2}e^{-i\phi_1 N/2}\right)_L\Big\rangle    \Big\langle\cdots\Big|.
\end{equation}
Nothing is transferred between the circular modes: $\hat n_R$ and $\hat n_L$ commute with the interaction, every branch has the same populations $|\alpha|^{2}/2$ in each mode, and the diagonal elements are strictly conserved. The effect resides entirely in the coherence between the two circular modes,
\begin{equation}
    \big\langle\hat a_R^{\dagger}\hat a_L\big\rangle
    =\sum_N \ee^{-|\beta|^{2}}\frac{|\beta|^{2N}}{N!}\,
    \frac{\alpha^{*}}{\sqrt2}\ee^{-i\phi_1 N/2}\,\frac{\alpha}{\sqrt2}\ee^{-i\phi_1 N/2}
    =\frac{|\alpha|^{2}}{2}\exp\left[|\beta|^{2}\left(\ee^{-i\phi_1}-1\right)\right] ,
    \label{eq:coh}
\end{equation}
whose phase, $|\beta|^2\sin\phi_1$, reproduces the classical rotation to leading order, while its modulus gives the loss of polarization,
\begin{equation}
    V=\exp\left[|\beta|^{2}\left(\cos\phi_1-1\right)\right]
    \simeq\exp\left[-\frac{|\beta|^{2}\phi_1^{2}}{2}\right].
    \label{eq:Vdeco}
\end{equation}

The depolarization \eqref{eq:Vdeco} is much weaker in the classical model. It arises there only from $\hat{\mathcal K}$, and gives $1-V_{\rm cl}\simeq|\beta|^2\phi_1^2/32$, sixteen times smaller than the quantum value. The excess depolarization $V_{\rm cl}-V$ is therefore the signature of quantumness in this scheme. However, it is of the second order in the coupling: the rotation angle is linear in $\phi_1$, whereas $1-V\simeq|\beta|^{2}\phi_1^{2}/2$ is quadratic:
\begin{equation}
    \mathrm{SNR}_{\rm deph}=(V_{\rm cl}-V)\,|\alpha|
    \simeq\frac{15}{32}|\beta|^{2}\phi_1^{2}|\alpha|.
\end{equation}

So, for this case, $|\langle\hat S_2\rangle_{\rm out}|=\frac{|\alpha|^{2}}{2}\;V\,\sin \left(|\beta|^{2}\sin\phi_1\right)$, giving the same SNR as for classical gravity to leading order. Thus, with coherent probe and pump, the scheme in Fig.~\ref{fig:schemes}(a) must be regarded rather as a measurement of the Skrotskii effect of classical general relativity than as a test of the quantum or classical nature of gravity.

\subsection{Stochastic extension}
\label{subsec:stoch}

The semiclassical evolution replaces the bilinear interaction \eqref{eq:Phi_q} by its mean-field form \eqref{eq:Phi_cl}. It is generated by
\begin{equation}
    H^{\rm cl}_{\rm int}
    =\frac{1}{2}\int d^3x\, h_{\mu\nu}\left[\langle\hat T\rangle\right]\,\hat T^{\mu\nu}
    =\frac{1}{2}\sum_{i,j}\int d^3x\, h^{(i)}_{\mu\nu}\left[\langle \hat T^{(i)}\rangle\right]\,\hat T^{(j)\mu\nu},
    \qquad i,j\in\{1,2,12\},
    \label{eq:HNL}
\end{equation}
where $h^{(i)}[\langle\hat T^{(i)}\rangle]$ is the metric sourced by the expectation value of $\hat T^{(i)}$, and only the terms identified in Sec.~\ref{sec:Hint} survive. Leaving aside the polarization-blind part,
\begin{equation}
    H^{\rm cl}_{\rm int}=-\hbar F(t)\left(\big\langle\hat S_3^{(2)}\big\rangle\hat S_3^{(1)}
    +\big\langle\hat S_3^{(1)}\big\rangle\hat S_3^{(2)}+\hat{\mathcal K}\right),
    \qquad \int\limits_{-\infty}^{\infty}dt\,F(t)=\phi_1 ,
    \label{eq:HNL2}
\end{equation}
with $F(t)\ge0$ the overlap profile of the pulses. This generator is nonlinear in the state and therefore inadmissible as a fundamental dynamics~\cite{bahrami2014schrodinger,polchinski1991weinberg}. A standard repair is to make the classical field stochastic~\cite{diosi1984gravitation,bahrami2014schrodinger,nimmrichter2015stochastic}: the matter is treated as an open system driven by the fluctuating field, and complete positivity requires its evolution to take the Lindblad form~\cite{bassi2017gravitational,Oppenheim:2018igd}
\begin{equation}
    \dot\rho=-\frac{i}{\hbar}\left[\hat H,\rho\right]+\sum_{a,b}\Gamma_{ab}\left(2\hat J_a\rho\hat J_b^\dagger
    -\hat J_b^\dagger\hat J_a\rho-\rho\hat J_b^\dagger\hat J_a\right),\qquad \Gamma\succeq0 ,
    \label{eq:Lindblad}
\end{equation}
whose jump operators $\hat J_a$ are the matter observables to which the fluctuating field couples. For diagonal $\Gamma$ the dissipator reduces to $\sum_a\Gamma_{aa}\mathcal D[\hat J_a]\rho$ with $\mathcal D[\hat J]\rho=2\hat J\rho\hat J^\dagger-\hat J^\dagger\hat J\rho-\rho\hat J^\dagger\hat J$. The useful fact is an operator identity: for any $\hat J$ and complex $c$,
\begin{equation}
    \mathcal D\left[\hat J+ic\right]\rho=\mathcal D\left[\hat J\right]\rho
    -i\left[c^*\hat J+c\hat J^\dagger,\rho\right],
    \label{eq:shift}
\end{equation}
which for Hermitian $\hat J$ and real $c$ reduces to $\mathcal D[\hat J]\rho-2ic[\hat J,\rho]$. An imaginary shift of the jump operator thus generates a Hamiltonian term at no cost in complete positivity, and choosing the shift to be an expectation value produces a mean-field Hamiltonian from a purely dissipative generator.

The obvious choice is to let the noise couple to the stress-energy operator itself, that is, to all of its components entering Eq.~\eqref{eq:HNL2},
\begin{equation}
    \hat J_a\in\big\{\hat S^{(1)}_3,\ \hat S^{(2)}_3,\ \hat X_1,\ \hat X^\dagger_1,\ \hat X_2,\ \hat X^\dagger_2,\ \hat P_1,\ \hat P^\dagger_1,\, \hat P_2,\ \hat P^\dagger_2\big\}
    \qquad
    \hat J_a\;\longrightarrow\;\hat J_a+i c_a\langle\hat J\rangle,
    \label{eq:collective}
\end{equation}
with shifts linear in the expectation values, on the grounds that the two pulses and their interference term source the metric at the same place and instant, so that a classical field cannot distinguish their contributions. By Eq.~\eqref{eq:shift}, reproducing Eq.~\eqref{eq:HNL2} exactly fixes the coefficient matrix in Eq.~\eqref{eq:Lindblad}. The pair and exchange components enter the
Hamiltonian only with their own expectation values, whereas the helicity components enter only through the mutual terms $\langle\hat S^{(2)}_3\rangle\hat S^{(1)}_3+\langle\hat S^{(1)}_3\rangle\hat S^{(2)}_3$, while the self-terms $\langle\hat S^{(j)}_3\rangle\hat S^{(j)}_3$ are absent because a single pulse is null dust. This requires, in the helicity block $\{\hat S^{(1)}_3,\hat S^{(2)}_3\}$,
\begin{equation}
    \Gamma_{ab}=F(t)\begin{pmatrix}0&1\\1&0\end{pmatrix},
\end{equation}
which has a negative eigenvalue $-F(t)$. Hence $\Gamma$ is not positive-semidefinite~\cite{Oppenheim:2018igd}, and the resulting evolution is not completely positive.

The alternative is an independent noise for each term of Eq.~\eqref{eq:HNL2} \cite{stefanov2025testing}, with the crossed shifts 
\begin{equation}
    \hat J_1=\hat S^{(1)}_3+\tfrac{i}{2}\langle\hat S^{(2)}_3\rangle,\quad
    \hat J_2=\hat S^{(2)}_3+\tfrac{i}{2}\langle\hat S^{(1)}_3\rangle,\quad
    \hat J_{X_i}=\hat X_i+\tfrac{i}{2}\langle\hat X_i\rangle,\quad
    \hat J_{P_i}=\hat P_i-\tfrac{i}{2}\langle\hat P_i\rangle ,
\end{equation}
and the same shifts for $\hat X_i^\dagger$ and $\hat P_i^\dagger$, at rates $F(t)$ for $\hat J_{1,2}$ and $F(t)/4$ for each of the eight interference jump operators. Including the Hermitian conjugates makes the dissipator symmetric under the exchange of the pulses. By Eq.~\eqref{eq:shift} the Hamiltonian parts cancel Eq.~\eqref{eq:HNL2} exactly, and the master equation becomes linear,
\begin{equation}
    \dot\rho=F(t)\left(\mathcal D[\hat S^{(1)}_3]+\mathcal D[\hat S^{(2)}_3]
    +\frac{1}{4}\sum_{i=1,2}\left(\mathcal D[\hat X_i]+\mathcal D[\hat P_i]+\mathcal D[\hat X^\dagger_i]+\mathcal D[\hat P^\dagger_i]\right)\right)\rho,
    \label{eq:master_cl}
\end{equation}
with a diagonal positive coefficient matrix. In this model the polarization of the probe does not rotate in the RH scheme, the helicity of each pulse is conserved on average, and both pulses depolarize at first order in $\phi_1$, $\delta\langle\hat S_{1,2}\rangle/\langle\hat S_{1,2}\rangle\simeq-\phi_1$, without enhancement by the photon number of the other pulse. Since the dissipator cancels the coherent interaction completely, the model does not reproduce the rotation of a probe by a strong classical pump. Hybrid classical-quantum models~\cite{kafri2014classical,tilloy2016sourcing,Oppenheim:2018igd} avoid this by keeping the bilinear interaction $\hat\Phi_q$ in the averaged dynamics and adding the minimal decoherence required by complete positivity.

This construction is a simplified, qualitative model and by no means the only possible one. An experimental test of such stochastic dynamics is possible in principle, but it should rest on a rigorous derivation, which is beyond the scope of this work. Nevertheless, it is an intriguing approach that, in our opinion, merits discussion.

\subsection{Test of quantum nature of gravity}
\label{subsec:HH}

In the $RH$ scheme the pump pulse is fully circularly polarized, so its helicity fluctuates only through its photon number. The substitution $\hat S_3\rightarrow\langle\hat S_3\rangle$, together with the cross term $\hat{\mathcal K}$, then reproduces the quantum rotation to first order in $\phi_1$, and the two models differ only by the second-order depolarization \eqref{eq:Vdeco}, which is sixteen times weaker in the classical model. The measurement determines $\phi_1$, and with it the gravitational coupling of angular momentum to light, but at first order it carries no information about whether the field mediating it is quantized.

The null test of Eq.~\eqref{HH}, performed with single photons in linear polarization, does not carry over to coherent states. For two linearly polarized coherent pulses the pair term $\hat{\mathcal K}$ does not vanish, and it correlates the pulses also in the classical model. The cross-correlation of the polarization signals therefore distinguishes the two models, but only as a ratio test, not as a null test.

The arrangement is shown in Fig.~\ref{fig:schemes}(b). The collision geometry is unchanged from the $RH$ case; what differs is the preparation, both pulses now being linearly polarized, and the detection, which requires an analyzer on each arm and the correlation of their signals.
In practice arm~1 carries a half-wave plate at $22.5^{\circ}$ followed by a polarizing beamsplitter and detectors $1,2$, measuring $\hat S^{(1)}_2$; arm~2 carries a quarter-wave plate at $45^{\circ}$ followed by a polarizing beamsplitter and detectors $3,4$, measuring $\hat S^{(2)}_3$. 

The correlation of the two signals is
\begin{eqnarray}
    \big|\big\langle\hat S_2^{(1)}\hat S_3^{(2)}\big\rangle\big|_{qu}&=&\frac{|\alpha|^2|\beta|^2}{4}\,V\,\sin\phi_1\simeq\frac{\phi_1|\alpha|^2|\beta|^2}{4},\\
    \big|\big\langle\hat S_2^{(1)}\hat S_3^{(2)}\big\rangle\big|_{cl}&\simeq&\frac{\phi_1|\alpha|^2|\beta|^2}{16},
\end{eqnarray}
with the quantum decoherence factor $V$ of Eq.~\eqref{eq:Vdeco}. To zeroth order in $\phi_1$ the variance factorizes, $\mathrm{Var}(\hat S_2^{(1)}\hat S_3^{(2)})=\mathrm{Var}(\hat S_2^{(1)})\mathrm{Var}(\hat S_3^{(2)})=|\alpha|^2|\beta|^2/16$, and the SNR per collision is
\begin{eqnarray}\label{eq:snrHH}
    {\mathrm{SNR}_{HH}}_{qu}&=&|\alpha||\beta|\,V\,\sin\phi_1\approx\phi_1 \sqrt{N_1N_2},\\
    {\mathrm{SNR}_{HH}}_{cl}&\approx&\frac{\phi_1}{4}\sqrt{N_1N_2}.
\end{eqnarray}

The two models thus differ by a factor of four in the correlation. A genuine null test requires a pump without a definite optical phase, for which $\hat{\mathcal K}=0$. We therefore keep the coherent H-polarized probe of the $HH$ scheme and replace the pump by a two-mode squeezed vacuum in the H and V modes,
\begin{equation}
    |\Psi^{(2)}\rangle=\frac{1}{\cosh r}\sum_{n=0}^{\infty}\tanh^n r\,|n_H,n_V\rangle,\qquad N_2=2\sinh^2r ,
\end{equation}
as produced by high-gain parametric down-conversion~\cite{iskhakov2012polarization}. In the circular basis this state is a product of single-mode squeezed vacua in the R and L modes. All its mean field and Stokes components vanish, $\langle\hat a_{R,L}^{(2)}\rangle=0$, and its helicity fluctuates strongly,
\begin{equation}
    \mathrm{Var}\big(\hat S_3^{(2)}\big)=\frac{N_2(N_2+2)}{4}.
\end{equation}

For classical gravity, $\hat{\mathcal K}=0$ because $\langle\hat a^{(2)}_{R,L}\rangle=0$, and the mean-field helicity terms vanish because $\langle\hat S_3^{(1)}\rangle=\langle\hat S_3^{(2)}\rangle=0$. The state remains a product to all orders in $\phi_1$, and
\begin{equation}
    \big\langle\hat S_2^{(1)}\hat S_3^{(2)}\big\rangle_{cl}=0 .
\end{equation}

For the quantum gravity, the direct calculation shows that $\langle\hat S_2^{(1)}\rangle=0$,
\begin{equation}
    \langle\hat S_1^{(1)}\rangle=\frac{N_1}{2}\left(1+N_2(N_2+2)\sin^2\phi_1\right)^{-1/2}
\end{equation}
and the correlation
\begin{equation}
    \big\langle\hat S_2^{(1)}\hat S_3^{(2)}\big\rangle_{qu}
    =-\frac{N_1}{4}\,\frac{N_2(N_2+2)\sin\phi_1\cos\phi_1}{\big(1+N_2(N_2+2)\sin^2\phi_1\big)^{3/2}}
    \simeq-\phi_1N_1\,\frac{N_2(N_2+2)}{4}.
\end{equation}
With $\mathrm{Var}(\hat S_2^{(1)})=N_1/4$ and the variance factorizing to zeroth order,
\begin{equation}\label{eq:snrHB}
    \mathrm{SNR}_{HB}=\phi_1\sqrt{N_1}\sqrt{N_2(N_2+2)}\simeq\phi_1\sqrt{N_1}\,N_2 ,
\end{equation}
against an exactly vanishing classical signal of gravitational origin. Compared with Eq.~\eqref{eq:snrHH}, the pump photon number enters linearly rather than as a square root, because the signal is set by $\mathrm{Var}(\hat S_3^{(2)})\propto N_2^2$. For $N_1=4\times10^{21}$ and $N_2\approx10^5$ (Ref.~\cite{iskhakov2012polarization}) one obtains $\mathrm{SNR}_{HB}\approx2.6\times10^{-41}$ per collision.

\section{Enhancement of SNR}
\label{sec:enhance}

Three measurements have been identified, with per-collision signal-to-noise ratios
\begin{equation}
    \mathrm{SNR}_{RH}=\phi_1\sqrt{N_1}\,N_2 ,
    \qquad
    \mathrm{SNR}_{HH}=\phi_1\sqrt{N_1N_2} ,
    \qquad
    \mathrm{SNR}_{HB}=\phi_1\sqrt{N_1}N_2 ,
    \label{eq:three}
\end{equation}
testing, respectively, the Skrotskii rotation of classical general relativity, the quantum-to-classical ratio of the polarization correlation, and the null test of the mean-field model with a squeezed-vacuum pump. For the benchmark of two counter-propagating kilojoule pulses at $\lambda=800$~nm focused to $\sigma=1~\mu$m, for which $N=4.0\times10^{21}$ and $\phi_1=4.2\times10^{-57}$, the first two are $1.1\times10^{-24}$ and $1.7\times10^{-35}$, while the HB scheme, limited by the squeezed-vacuum pump with $N_2\approx10^5$, gives $2.6\times10^{-41}$.

The measurements differ only in how the photon number enters, and the ordering is instructive: the mean rotation is linear in the source photon number $N_2$ and gains a further $\sqrt{N_1}$ from the read-out of the probe, whereas the correlation gains only $\sqrt{N_1N_2}$ because it is driven by fluctuations (unless the pump fluctuations are enhanced, as in the HB scheme). Thus, any enhancement that increases $\phi_1$ itself benefits all SNRs equally.

\emph{Wavelength enhancement.}
In Eq.~\eqref{eq:phi}, one can see that the only geometric lever is the focal spot, entering as $1/(\sigma_1^2+\sigma_2^2)$; nothing in the longitudinal profile survives, since the pulse lengths $L_1$ and $L_2$ are canceled by the mode volume normalization and the overlap integral. At the diffraction limit, the waist of a pulse scales with the wavelength, $\sigma\simeq\lambda/2$, and while $\phi_1=2.6\times10^{-56}$ at $800$~nm, $\phi_1=1.7\times10^{-48}$ at $1$~{\AA} for X-rays. At fixed pulse energy $N\propto\lambda$, so that $\mathrm{SNR}_{RH}\propto\lambda^{-1/2}$ and $\mathrm{SNR}_{HH}\propto\lambda^{-1}$. Shorter wavelengths are thus preferred at fixed pulse energy, but at the current stage of engineering development this advantage is not realizable: X-ray free-electron lasers deliver millijoule \cite{emma2010first,halavanau2020population} rather than kilojoule pulses, and the resulting sensitivity is about eight orders of magnitude below the optical case, despite a focus tighter by a factor of five.

\emph{Cavity enhancement.} If the same pulses interact $\mathcal N_c$ times before being read out, then the Heisenberg displacements add in amplitude and the signal grows linearly, because $\phi_1\rightarrow\mathcal N_c\phi_1$, while the noise is fixed by the single read-out. An optical cavity is particularly well suited to this. Indeed, $\hat S_3$ commutes with $H_{\rm int}$, so the helicity component that drives the effect is conserved and the same fluctuation is written in on every pass; the displacements therefore add coherently rather than performing a random walk, which is precisely the condition for the linear rather than square-root scaling. A cavity is possible here because the pulses share a single optical axis, overlap fully along it, and carry the collinear azimuthal currents. Note, however, that then the QED (Euler-Heisenberg) photon-photon interaction effect constitutes the dominant background~\cite{mehdi2026quantum}.

The enhancement consumes no additional source power, since the same photons are reused, but it transfers the burden to the cavity mirrors, which must survive the full pulse on every round trip.

The relevant characteristic parameter is the finesse, not the quality factor: $\mathcal F\simeq2\pi Q/(\omega\tau_{\rm rt})$,
and the number of round trips is $\simeq\mathcal F/2\pi$; in a linear cavity the pulses meet twice per round trip, so that $\mathcal N_c\simeq\mathcal F/\pi$. The cavity should also be short to maximize $\mathcal F$ for given mirror losses and to keep the beam near its waist. With $\sigma=1~\mu$m at $\lambda=800$~nm the Rayleigh range is $z_R=\pi\sigma^{2}/\lambda=3.9~\mu$m, so a near-confocal design of length $\sim2z_R\simeq8~\mu$m holds the beam within one Rayleigh range of the focus throughout the round trip and preserves the $\sigma^{-2}$ scaling of the coupling. The round-trip time is then $5\times10^{-14}$~s, and $\mathcal F=10^{4}$ corresponds to a storage time of $\simeq80$~ps and a total path of $\simeq2.5$~cm, which is modest by any standard, and far shorter than the coherence length of the sources considered.

This is the point at which the tight focus, which elsewhere in this paper is an obstacle, becomes an advantage: because $z_R$ is small the cavity can be made microscopic, and a microscopic cavity reaches a given finesse with far smaller accumulated path than a macroscopic one. Microcavities and whispering-gallery resonators routinely achieve finesses of $10^{5}$ and above over dimensions of tens of microns. These, however, operate at low power: a kilojoule pulse on a mirror a few microns from the focus carries a fluence of order $10^{10}$~J/cm$^2$, about ten orders of magnitude above the damage threshold of optical coatings, so the cavity enhancement applies only at correspondingly reduced pulse energy.

\emph{Squeezed-state enhancement.}
The correlation measured in the $HH$ configuration is driven by the helicity \emph{fluctuations} of the pulses rather than by their means, and it is therefore sensitive to the noise distribution of the input states. This is most easily seen by rewriting Eq.~\eqref{eq:snrHH}. Starting from the correlation coefficient,
\begin{equation}\label{eq:snrratio}
    \mathrm{SNR}_{HH}=\frac{\mathrm{Cov}\left(\hat S_2^{(1)},\hat S_3^{(2)}\right)}{\Delta\hat S_2^{(1)}\,\Delta\hat S_3^{(2)}}=2\phi_1\big\langle\hat S_1^{(1)}\big\rangle\,
    \frac{\Delta\hat S_3^{(2)}}{\Delta\hat S_2^{(1)}}\; ,
\end{equation}
where the Heisenberg evolution $\hat S_2^{(1)}\rightarrow\hat S_2^{(1)}+2\phi_1\hat S_1^{(1)}\hat S_3^{(2)}$ is used together with $\langle\hat S_3^{(2)}\rangle=0$, and the covariance is
\begin{equation}
    \mathrm{Cov}\left(\hat S_2^{(1)},\hat S_3^{(2)}\right)
    =2\phi_1\big\langle\hat S_1^{(1)}\big\rangle
    \big\langle\left(\hat S_3^{(2)}\right)^{2}\big\rangle
    =2\phi_1\big\langle\hat S_1^{(1)}\big\rangle
    \left(\Delta\hat S_3^{(2)}\right)^{2}.
\end{equation}

For coherent inputs, $\langle\hat S_1^{(1)}\rangle=N_1/2$ and $\Delta\hat S_2^{(1)}=\Delta\hat S_3^{(2)}=\sqrt{N_j}/2$, recovering $\phi_1\sqrt{N_1N_2}$. Equation~\eqref{eq:snrratio} is the useful form because it shows that the variances of the signals act in opposite senses. The fluctuation of the source helicity appears in the numerator: it is the quantity that is written into the partner pulse, and it should be made as large as possible. The fluctuation of the probe quadrature appears in the denominator: it is the noise against which the signal is detected, and it should be made as small as possible. Crucially, the two belong to different pulses, so no uncertainty relation connects them, and both may be optimized at once.

Writing the two squeezing parameters as
\begin{equation}
    \Delta\hat S_3^{(2)}=\frac{\sqrt{N_2}}{2}\,\ee^{+q_1} ,
    \qquad
    \Delta\hat S_2^{(1)}=\frac{\sqrt{N_1}}{2}\,\ee^{-q_2} ,
\end{equation}
that is, anti-squeezing the source helicity and squeezing the read-out quadrature, Eq.~\eqref{eq:snrratio} gives
\begin{equation}
    \mathrm{SNR}=\phi_1\sqrt{N_1N_2}\;\ee^{q_1+q_2} .
    \label{eq:snrsq}
\end{equation}
The gain is exponential in the sum of the two parameters and symmetric between them.

However, for states of fixed photon number the anti-squeezed quadrature cannot exceed the full range of its operator, $\Delta\hat S_3^{(2)}\le N_2/2$, whence $e^{q_1}\le\sqrt{N_2}$. On the read-out pulse the uncertainty relation $\Delta\hat S_2^{(1)}\Delta\hat S_3^{(1)}\ge\tfrac12|\langle\hat S_1^{(1)}\rangle|$ forces the conjugate component to grow, $\Delta\hat S_3^{(1)}=\tfrac12\sqrt{N_1}\,e^{+q_2}$, which is likewise bounded by $N_1/2$ and gives $e^{q_2}\le\sqrt{N_1}$. Hence,
\begin{equation}
    \ee^{q_1+q_2}\;\le\;\sqrt{N_1N_2},
    \qquad
    \mathrm{SNR}^{\max}=\phi_1N_1N_2 .
    \label{eq:sqceiling}
\end{equation}

Polarization squeezing of about ten decibels is established practice, which corresponds to $q\simeq1.15$ and a gain of order ten when applied to both pulses, and the exponential form of Eq.~\eqref{eq:snrsq} makes further progress attractive.

However, it should be mentioned that Eq.~\eqref{eq:snrratio} contains $\langle\hat S_1^{(1)}\rangle$, which is not independent of $q_2$: strong squeezing of $\hat S_2^{(1)}$ anti-squeezes $\hat S_3^{(1)}$ until the state wraps the Poincar\'e sphere and the mean polarization shortens. The effect is negligible at the few-decibel level considered here, but becomes important well before the formal ceiling is approached, so that the ceiling \eqref{eq:sqceiling} is not available by squeezing alone.

\emph{Polarization cat states}. There is no doubt that NOON states, a strong tool of quantum metrology~\cite{lee2002quantum}, can help to enhance the SNR. However, there are a very large number of photons here, and NOON states with macroscopic $N$ have no known preparation route. For this reason, we consider a polarization analogue of the NOON state, a superposition of the two circular coherent states (a form of macroscopic Schr\"odinger cat state~\cite{yurke1986generating,ourjoumtsev2007generation}),
\begin{equation}
    \big|\Psi_{\rm cat}\big\rangle
    =\frac{1}{\sqrt{2\left(1+\ee^{-|\beta|^{2}}\right)}}
    \left(\big|\beta_R,0_L\big\rangle+\big|0_R,\beta_L\big\rangle\right),
    \label{eq:cat}
\end{equation}
which has $\langle\hat S_3\rangle=0$ by symmetry and
\begin{equation}
    \left(\Delta\hat S_3\right)^{2}
    =\frac{\langle\hat n^{2}\rangle}{4}
    =\frac{N^{2}+N}{4\left(1+\ee^{-N}\right)}\;\sim\;N^{2}.
\end{equation}
Thus, using $|\Psi_{\rm cat}\rangle$ instead of $|\beta_H,0_V\rangle$ in the HH-scheme increases the SNR by a factor $\sqrt{N_2}$, saturating the bound $\ee^{q_1}\le\sqrt{N_2}$, in principle the same gain as a genuine NOON state. The preparation, however, remains the main obstacle: optical cat states have been demonstrated only with $|\beta|^2$ of a few photons~\cite{ourjoumtsev2007generation}, and about 100 photons in microwave circuit QED~\cite{vlastakis2013deterministically}, while the largest polarization-entangled light pulses produced so far contain $\sim10^5$ photons~\cite{iskhakov2012polarization}, all far below the $10^{21}$ photons of a kilojoule pulse.

The characteristic weakness of both NOON and cat states is their fragility: under photon loss at rate $\kappa$ the superposition decays at rate $N\kappa$, so the lifetime falls as $1/N$ precisely where the gain rises as $N$, and the product is fixed by the loss. Within the interaction itself this is not the limiting factor, because the interaction time is exceedingly short. The pulses overlap for a time $\tau\sim L/c$, which for $L=3~\mu$m is $10^{-14}$~s, compared with the microseconds or milliseconds of trapped-ion or microwave-cavity metrology. The state must, however, be prepared before the collision and analyzed after it, and since the loss of a single photon reveals the branch, the superposition must survive the whole optical path with a loss probability below $1/N$.

\emph{Orbital angular momentum enhancement.}
All results are obtained from the helicity of the EM pulses, and adding orbital angular momentum (OAM)~\cite{allen1992orbital} can be considered as a way to enhance the effect. Replacing the circular basis by Laguerre-Gaussian modes $|\pm\ell\rangle$ gives an isomorphic $SU(2)$ structure on the higher-order Poincar\'e sphere, with the petal modes $(|{+}\ell\rangle+|{-}\ell\rangle)/\sqrt2$ playing the role of $|H\rangle$. If the coupling of the total angular momenta has the same structure as the helicity coupling derived here, which remains to be shown, then $\phi_1$ scales with the angular momenta of the pulses as $\ell_1\ell_2$. But because $\phi_1$ arises beyond leading paraxial order it carries $\sigma_1^2+\sigma_2^2$ in the denominator, and for a Laguerre-Gaussian mode the intensity sits on a ring of radius $\rho_{\rm peak}=\sigma\sqrt{\ell/2}$. The effective transverse size grows as $\sqrt{\ell}$ and the coupling is diluted accordingly, and the net enhancement then scales as the harmonic mean $2\ell_1\ell_2/(\ell_1+\ell_2)$, i.e.\ as $\ell$ for equal charges, up to a numerical factor that requires the explicit evaluation of the OAM terms of $\hat{\mathcal T}_1$.

\section{Conclusions}
\label{sec:conclusions}

The substantive content of this work is the identification of polarization as a gravitational observable. Three features deserve emphasis.

The interaction reduces to the phase operator $\hat\Phi=2\phi_1\hat S_3^{(1)}\hat S_3^{(2)}$, a controlled-phase coupling of exactly the type that underlies proposed tests of gravitational entanglement with massive systems. Unlike those proposals, every quantity entering it is computed from first principles, to first order in the paraxial parameter: there is no mesoscopic object to model, no internal structure, no uncontrolled center-of-mass wavefunction; the source is an electromagnetic field whose stress tensor is known exactly.

The configurations analyzed here separate the competing hypotheses, all accessible to conventional Stokes polarimetry. The $RH$ rotation measures the Skrotskii effect of classical general relativity, that is gravitational Faraday rotation of light by light, which has never been observed in this form. The correlation $\langle\hat S_2^{(1)}\hat S_3^{(2)}\rangle$ distinguishes quantum from classical gravity by a factor of four for coherent pulses, and becomes a null test when the pump is a squeezed vacuum. It then vanishes identically in the mean-field and in the dissipative stochastic theory, and is nonzero only if the metric is quantized, a conclusion that does not depend on the computed value of $\phi_1$. 

These conclusions concern the gravitational contribution. The QED photon--photon interaction, maximal for counter-propagating pulses, produces polarization effects of the same operator structure that are many orders of magnitude larger, and, being quantum, it correlates the pulses also in the squeezed-vacuum scheme. A nonzero correlation therefore falsifies the mean-field hypothesis only after the QED contribution has been separated, for instance through its different frequency dependence, $\propto\omega_1\omega_2$ against the frequency-independent $\phi_1$. Whether the helicity--helicity part of the Euler--Heisenberg coupling vanishes in this geometry, which would remove the background for the null test, requires a separate calculation.

Finally, we regard the value of the present analysis as lying elsewhere: in establishing that gravitational light-by-light interaction has the structure of a polarization-entangling gate, and that the competing accounts of the gravitational field make quantitatively different and in principle experimentally distinguishable predictions for a Stokes measurement.

Among the enhancements discussed in Sec.~\ref{sec:enhance}, the largest gain comes from nonclassical states of the pulses. Combining all of them at their formal limits gives the upper estimate
\begin{equation}
    \mathrm{SNR}\sim \phi_1 N_1 N_2\, \frac{\mathcal F}{\pi}\, \ell\approx 10^{-7},
\end{equation}
per collision, with a cavity of finesse $\mathcal F=10^{5}$, an orbital charge $\ell=10$, and $N_1=N_2=10^{22}$. This is an upper bound rather than a projection: it assumes a squeezed-vacuum pump of $10^{22}$ photons, probe squeezing at the quantum ceiling, a cavity that survives kilojoule pulses, and an orbital enhancement that remains to be derived, all far beyond present capabilities. It nevertheless shows that no fundamental limit prevents polarimetry from becoming a tool for probing the quantum nature of gravity.

\section*{Acknowledgments}
V.S. and A.S. acknowledge financial support from the Swiss National Science Foundation (SNSF) grants No. 200021\_212872 and IZCO-0-240509.

\appendix

\section{Calculation of phases}
\label{app:phases}

Below we calculate the phases generated by the interaction Hamiltonian \eqref{eq:Hint} at zeroth order in $e_j$ ($\phi_0$) and at second order in $e_j$ ($\hat\Phi_1$ and $\hat\Phi^{(12)}_1$). The amplitudes $\mathcal T_j=2\sqrt2\,\hbar\omega_j/(\pi^{3/2}\sigma_j^2L_j)$ are those of Eq.~\eqref{eq:T1}, so that
\begin{equation}
    \mathcal T_1\mathcal T_2=\frac{8\,\hbar\omega_1\,\hbar\omega_2}{\pi^3\sigma_1^2L_1\sigma_2^2L_2}.
\end{equation}

\begin{eqnarray}
\hat\Phi^{(1)\rightarrow(2)}_0&=&-\frac{1}{\hbar}\int dt\,d^{3}x\;\mathcal{H}^{(1)\rightarrow(2)}=\frac{1}{2\hbar}\int dt\,d^3x\,\frac{16\pi G}{c^4}\,\mathcal T_1
\exp\left[-\frac{2(z-ct)^{2}}{L_{1}^{2}}\right]\hat n^{(1)}\,\mathfrak{F}_0(\sigma_1;x,y)\,\mathfrak{M}_0{}^{\mu\nu}\times\nonumber\\
&&\times\,\mathcal T_2\exp\left[-\frac{2(z+ct)^{2}}{L_{2}^{2}}-\frac{2(x^2+y^2)}{\sigma_{2}^{2}}\right]\hat n^{(2)}\,\tilde{\mathfrak{M}}_0{}_{\mu\nu}=\nonumber\\
&=&\frac{8\pi G}{c^5\hbar}\,\mathcal T_1\mathcal T_2\,\hat n^{(1)}\hat n^{(2)}
\int d(ct)\,dz\,\exp\left[-\frac{2(z-ct)^{2}}{L_{1}^{2}}-\frac{2(z+ct)^{2}}{L_{2}^{2}}\right]\times\nonumber\\
&&\times\int dx\,dy\;\mathfrak{F}_0(\sigma_1;x,y)\exp\left[-\frac{2(x^2+y^2)}{\sigma_{2}^{2}}\right]
\left(\mathfrak{M}_0{}^{\mu\nu}\tilde{\mathfrak{M}}_0{}_{\mu\nu}\right)=\nonumber\\
&=&\frac{8\pi G}{c^5\hbar}\,\mathcal T_1\mathcal T_2\,\hat n^{(1)}\hat n^{(2)}\,
\frac{\pi L_1L_2}{4}\cdot4\cdot\left(-\frac{\pi\sigma_1^2\sigma_2^2}{16}\ln\frac{\sigma_1^2+\sigma_2^2}{\sigma_1^2}\right)= \nonumber\\
&=&-\frac{8\pi G}{c^5\hbar}\,\frac{8\,\hbar\omega_1\,\hbar\omega_2}{\pi^3\sigma_1^2L_1\sigma_2^2L_2}\,
\frac{\pi^2L_1L_2\sigma_1^2\sigma_2^2}{16}\ln\frac{\sigma_1^2+\sigma_2^2}{\sigma_1^2}\;\hat n^{(1)}\hat n^{(2)}= \nonumber\\
&=&-\frac{4\,\hbar\omega_1\,\hbar\omega_2}{E_P^2}\ln\!\left(1+\frac{\sigma_2^2}{\sigma_1^2}\right)\hat n^{(1)}\hat n^{(2)}
=-\frac{16\,\hbar\omega_1\,\hbar\omega_2}{E_P^2}\ln\!\left(1+\frac{\sigma_2^2}{\sigma_1^2}\right)\hat S^{(1)}_0\hat S^{(2)}_0 =\phi^{(1)\rightarrow(2)}_0\hat S^{(1)}_0\hat S^{(2)}_0,
\end{eqnarray}
where $\tilde{\mathfrak{M}}_0{}^{\mu\nu}=\Lambda^\mu{}_{\alpha}\Lambda^\nu{}_{\beta}\,\mathfrak{M}_0{}^{\alpha\beta}$, with
$\Lambda=\mathrm{diag}(1,1,-1,-1)$ the rotation by $\pi$ about the $x$ axis, is $\mathfrak{M}_0$ for propagation along $-z$, so that
$\mathfrak M_0{}^{\mu\nu}\tilde{\mathfrak M}_{0\,\mu\nu}=4$.

Exchanging the roles of the pulses, with $\mathfrak F_0(\rho=0)=0$ for the field of pulse~2, gives
\begin{equation}
    \phi^{(2)\rightarrow(1)}_0=-\frac{16\,\hbar\omega_1\,\hbar\omega_2}{E_P^2}\ln\!\left(1+\frac{\sigma_1^2}{\sigma_2^2}\right),
\end{equation}
which coincides with $\phi^{(1)\rightarrow(2)}_0$ for $\sigma_1=\sigma_2$. For unequal widths the two differ by a constant. The transverse problem is a two-dimensional Poisson equation, so $\mathfrak F_0$ is defined only up to an additive constant, and fixing it on the beam axis sets the zero of each potential at a $\sigma_j$-dependent level. This ambiguity is the gravitational analogue of the infrared sensitivity of the Coulomb phase. The helicity couplings carry no such constant: the spin--spin term is a contact interaction and the cross term is local, so both are infrared finite and equal in the two directions. Since both directions describe the same interaction, we take their mean,
\begin{equation}
    \phi_0=\frac{1}{2}\left(\phi^{(1)\rightarrow(2)}_0+\phi^{(2)\rightarrow(1)}_0\right)=-\frac{16\,\hbar\omega_1\,\hbar\omega_2}{E_P^2}\ln\!\left(\frac{\sigma_1^2+\sigma_2^2}{\sigma_1 \sigma_2}\right),
\end{equation}
which depends on the choice of reference and multiplies $\hat S^{(1)}_0\hat S^{(2)}_0$, an operator that commutes with all Stokes operators. The negative sign of $\phi_0$ is also a consequence of the reference $\mathfrak F_0(\rho=0)=0$, which places the zero of the potential at its minimum, on the beam axis. Referred to a point far from the beams, $\phi_0$ is positive, as expected for the attraction of counter-propagating pulses, and grows logarithmically with the reference distance. Only its dependence on $\sigma_1^2+\sigma_2^2$ is convention independent; the term $\ln\sigma_1\sigma_2$ reflects the two on-axis references.

At second order in $e_j$, $\mathcal{H}^{(1)\rightarrow(2)}$ gives the spin--spin term. For two pulses counter-propagating along the $z$ axis it reads
\begin{eqnarray}
\hat\Phi^{(1)\rightarrow(2)}_1&=&-\frac{1}{\hbar}\int dt\,d^{3}x\;\mathcal{H}^{(1)\rightarrow(2)}
=\frac{1}{2\hbar}\int dt\,d^3x\,\frac{16\pi G}{c^4}\,\mathcal T_1\exp\left[-\frac{2(z-ct)^{2}}{L_{1}^{2}}\right]
\left(\frac{4\hat{S}^{(1)}_3}{k_1\sigma_1^2}\,\mathfrak{F}_1(\sigma_1;x,y)\,\mathfrak{M}_1[-y,x]{}^{\mu\nu}\right)\times\nonumber\\
&&\times\,\mathcal T_2\exp\left[-\frac{2(z+ct)^{2}}{L_{2}^{2}}-\frac{2(x^2+y^2)}{\sigma_{2}^{2}}\right]
\left(\frac{4\hat{S}^{(2)}_3}{k_2\sigma_2^2}\,\tilde{\mathfrak{M}}_1{}_{\mu\nu}\right)=\nonumber\\
&=&\frac{8\pi G}{c^5\hbar}\,\mathcal T_1\mathcal T_2\,\frac{4\hat{S}^{(1)}_3}{k_1\sigma_1^2}\frac{4\hat{S}^{(2)}_3}{k_2\sigma_2^2}
\int d(ct)\,dz\,\exp\left[-\frac{2(z-ct)^{2}}{L_{1}^{2}}-\frac{2(z+ct)^{2}}{L_{2}^{2}}\right]\times\nonumber\\
&&\times\int dx\,dy\;\mathfrak{F}_1(\sigma_1;x,y)\exp\left[-\frac{2(x^2+y^2)}{\sigma_{2}^{2}}\right]
\left(\mathfrak{M}_1[-y,x]{}^{\mu\nu}\tilde{\mathfrak{M}}_1{}_{\mu\nu}\right)=\nonumber\\
&=&\frac{8\pi G}{c^5\hbar}\,\mathcal T_1\mathcal T_2\,\frac{4\hat{S}^{(1)}_3}{k_1\sigma_1^2}\frac{4\hat{S}^{(2)}_3}{k_2\sigma_2^2}\,
\frac{\pi L_1L_2}{4}\times\nonumber\\
&&\times\int dx\,dy\,\frac{\sigma_1^4}{16(x^2+y^2)}\left(1-\exp\left[-\frac{2(x^2+y^2)}{\sigma_1^2}\right]\right)
\exp\left[-\frac{2(x^2+y^2)}{\sigma_{2}^{2}}\right]\,4(x^2+y^2)=\nonumber\\
&=&\frac{8\pi G}{c^5\hbar}\,\mathcal T_1\mathcal T_2\,\frac{4\hat{S}^{(1)}_3}{k_1\sigma_1^2}\frac{4\hat{S}^{(2)}_3}{k_2\sigma_2^2}\,
\frac{\pi L_1L_2}{4}\,\frac{\pi\sigma_1^4\sigma_2^4}{8(\sigma_1^2+\sigma_2^2)}=\nonumber\\
&=&\frac{8\pi G}{c^5\hbar}\,\frac{8\,\hbar\omega_1\,\hbar\omega_2}{\pi^3\sigma_1^2L_1\sigma_2^2L_2}\,
\frac{4\hat{S}^{(1)}_3}{k_1\sigma_1^2}\frac{4\hat{S}^{(2)}_3}{k_2\sigma_2^2}\,
\frac{\pi L_1L_2}{4}\,\frac{\pi\sigma_1^4\sigma_2^4}{8(\sigma_1^2+\sigma_2^2)}=\nonumber\\
&=&\frac{32\,\hbar\omega_1\,\hbar\omega_2}{E_P^2}\,\frac{1}{k_1k_2(\sigma_1^2+\sigma_2^2)}\,\hat{S}^{(1)}_3\hat{S}^{(2)}_3=\phi^{(1)\rightarrow(2)}_1\,\hat{S}^{(1)}_3\hat{S}^{(2)}_3,
\label{eq:phi1}
\end{eqnarray}
where $\tilde{\mathfrak M}_1{}^{\mu\nu}=\Lambda^\mu{}_{\alpha}\Lambda^\nu{}_{\beta}\,\mathfrak M_1[y,x]^{\alpha\beta}$ is the spin block of pulse~2, obtained from that of pulse~1 by evaluating it at the rotated point $(x,-y,-z)$ and rotating it with $\Lambda$. This gives $\mathfrak M_1[-y,x]^{\mu\nu}\tilde{\mathfrak M}_1{}_{\mu\nu}=4(x^2+y^2)$. Since the spin--spin interaction is a contact term, no reference point enters, and the two directions coincide:
\begin{equation}
    \phi^{(1)\rightarrow(2)}_1=\phi^{(2)\rightarrow(1)}_1=\phi_1=\frac{32\,\hbar\omega_1\,\hbar\omega_2}{E_P^2}\,\frac{1}{k_1k_2(\sigma_1^2+\sigma_2^2)}.
\end{equation}

The cross term $\hat T^{(12)}$ acts both as source and as probe, so its self-interaction carries the factor $\tfrac14$ of the effective Hamiltonian rather than the $\tfrac12$ of a cross term between distinct sources, i.e.\ one half of $\mathcal{H}^{(12)\rightarrow(12)}$. With the local metric \eqref{eq:h12} it gives
\begin{eqnarray}
\hat\Phi_1^{(12)}&=&-\frac{1}{2\hbar}\int dt\,d^{3}x\;\mathcal{H}^{(12)\rightarrow(12)}=
\nonumber\\
&=&-\frac{1}{4\hbar}\int dt\,d^3x\,\frac{16\pi G}{c^4}\,\frac{\mathcal T_1\mathcal T_2}{4k_1k_2}\,
\exp\left[-2(x^2+y^2)\left(\frac{1}{\sigma_1^2}+\frac{1}{\sigma_2^2}\right)-\frac{2(z-ct)^2}{L_1^2}-\frac{2(z+ct)^2}{L_2^2}\right]\times\nonumber\\
&&\times\Big\{\left[\hat P_1\mathfrak M^-+\hat P_2\mathfrak M^+\right]e^{i\Phi_{\rm p}}
+\left[\hat X_1\mathfrak M^-+\hat X_2\mathfrak M^+\right]e^{i\Phi_{\rm e}}+\text{h.c.}\Big\}_{\mu\nu}\times\nonumber\\
&&\times\Big\{\left[\hat P_1\mathfrak M^-+\hat P_2\mathfrak M^+\right]e^{i\Phi_{\rm p}}
-\left[\hat X_1\mathfrak M^-+\hat X_2\mathfrak M^+\right]e^{i\Phi_{\rm e}}+\text{h.c.}\Big\}^{\mu\nu}=\nonumber\\
&=&-\frac{\pi G}{c^5\hbar\,k_1k_2}\,\mathcal T_1\mathcal T_2
\int d(ct)\,dz\,\exp\left[-\frac{2(z-ct)^{2}}{L_{1}^{2}}-\frac{2(z+ct)^{2}}{L_{2}^{2}}\right]
\int dx\,dy\,\exp\left[-2(x^2+y^2)\left(\frac{1}{\sigma_1^2}+\frac{1}{\sigma_2^2}\right)\right]\times\nonumber\\
&&\times\left(\mathfrak M^{-}{}_{\mu\nu}\mathfrak M^{+\,\mu\nu}\right)
\left[\hat P_1\hat P_1^\dagger+\hat P_1^\dagger\hat P_1+\hat P_2\hat P_2^\dagger+\hat P_2^\dagger\hat P_2
-\hat X_1\hat X_1^\dagger-\hat X_1^\dagger\hat X_1-\hat X_2\hat X_2^\dagger-\hat X_2^\dagger\hat X_2\right]=\nonumber\\
&=&-\frac{\pi G}{c^5\hbar\,k_1k_2}\,\mathcal T_1\mathcal T_2\,
\frac{\pi L_1L_2}{4}\,\frac{\pi\sigma_1^2\sigma_2^2}{2(\sigma_1^2+\sigma_2^2)}\cdot4\cdot\left[-8\,\hat S^{(1)}_3\hat S^{(2)}_3+2\right]=\nonumber\\
&=&\frac{32\pi G}{c^5\hbar\,k_1k_2}\,\frac{8\,\hbar\omega_1\,\hbar\omega_2}{\pi^3\sigma_1^2L_1\sigma_2^2L_2}\,
\frac{\pi^2L_1L_2\sigma_1^2\sigma_2^2}{8(\sigma_1^2+\sigma_2^2)}\left(\hat S^{(1)}_3\hat S^{(2)}_3-\frac14\right)=\nonumber\\
&=&\frac{32\,\hbar\omega_1\,\hbar\omega_2}{E_P^2}\,\frac{1}{k_1k_2(\sigma_1^2+\sigma_2^2)}\left(\hat S^{(1)}_3\hat S^{(2)}_3-\frac14\right)=\phi_1\left(\hat S^{(1)}_3\hat S^{(2)}_3-\frac14\right),
\label{eq:phi12}
\end{eqnarray}
with the pair and exchange operators $\hat P_i$, $\hat X_i$ defined after Eq.~\eqref{eq:T12}; terms oscillating as $e^{\pm2i\Phi_{\rm p,e}}$ vanish on integration. The constant $-\phi_1/4$ arises from the commutators in $\hat P_i\hat P_i^\dagger$ and is dropped by normal ordering. It is present even when both modes are empty, is independent of the state, and is removed by normal ordering of $\hat T_{\mu\nu}$; it has no observable consequence.

In semiclassical gravity the cross term has a different operator structure:
\begin{equation}
    \hat\Phi^{(12)}_{1,\rm cl}=\frac{\phi_1}{4}
    \sum_{i=1,2}\left[\left(\langle\hat X_i\rangle\hat X_i^\dagger+\langle\hat X_i^\dagger\rangle\hat X_i\right)
    -\left(\langle\hat P_i\rangle\hat P_i^\dagger+\langle\hat P_i^\dagger\rangle\hat P_i\right)
    \right]=\phi_1\hat{\mathcal K}.
    \label{eq:phi12cl}
\end{equation}
For states without a definite optical phase, such as Fock states $\langle\hat X_i\rangle=\langle\hat P_i\rangle=0$ and $\hat{\mathcal K}$ vanishes identically.

\bibliography{base1}

\end{document}